\documentclass[aps,pra,preprint,onecolumn,titlepage,tightenlines,a4paper,11pt,
    groupedaddress,amsmath,amssymb,showkeys,nofootinbib]{revtex4-2}

\usepackage{graphicx}
\usepackage[colorlinks=true,linkcolor=black,citecolor=blue,urlcolor=blue]{hyperref}
\hypersetup{
    pdftitle={Quantum thermodynamics and its applications in quantum energy devices},
    pdfauthor={BAI Siyuan, WU Wei, AN Junhong}
}

\begin{document}

\title{Quantum thermodynamics and its applications in quantum energy devices}
\thanks{This paper is an English translation of the original Chinese article published in
    \href{https://doi.org/10.7498/aps.75.20260708}{Acta Phys. Sin. \textbf{75}, 170603 (2026)}.}

\author{Si-Yuan Bai}
\author{Wei Wu}
\author{Jun-Hong An}
\email[Corresponding author, ]{anjhong@lzu.edu.cn}
\affiliation{\small Gansu Provincial Research Center for Basic Disciplines of Quantum Physics, Key Laboratory of
Quantum Theory and Applications of Ministry of Education, Key Laboratory of Theoretical Physics
of Gansu Province, Lanzhou Center for Theoretical Physics (National Natural Science Foundation
of China), School of Physical Science and Technology, Lanzhou University, Lanzhou 730000, China}

\begin{abstract}
Recent advances in quantum technologies have given rise to quantum thermodynamics, which redefines thermodynamic concepts and reformulates thermodynamic laws for quantum systems far from equilibrium. Theoretically, it modernizes nineteenth-century thermodynamics and extends it into the quantum domain; practically, it enables energy devices surpassing classical limits. Here, we review the theoretical frameworks and recent progress in quantum thermodynamics. We first discuss nonequilibrium dynamics of open systems and the microscopic mechanisms underlying quantum thermalization. Using the exact master equation derived via the Feynman--Vernon influence functional, we analyze the non-Markovian relaxation of a harmonic oscillator strongly coupled to a reservoir, revealing that thermalization is determined by the energy-spectrum characteristics of the composite system. We then elaborate on the two-point measurement scheme for defining work, heat, and entropy, and review their fluctuation theorems. In particular, we show that a generalized energy-exchange fluctuation theorem holds for arbitrary system--reservoir coupling strengths via an effective temperature. On the application side, we review several quantum thermodynamic devices. For quantum thermometry, criticality associated with bound-state formation can overcome the divergence of measurement error at low temperatures. For quantum heat engines, we highlight how quantum coherence and squeezing can surpass the classical Carnot efficiency. For quantum batteries, we discuss the collective charging advantage, a bound-state-assisted wireless charging protocol immune to decoherence, and a nitrogen-vacancy scheme that suppresses self-discharging. Together, these results illustrate how quantum effects can enhance energy device performance and point toward future quantum thermodynamic technologies.
\end{abstract}

\maketitle

\section{Introduction}

From the late 18th century to the mid-19th century, the invention of the steam engine, grounded
in classical thermodynamics, catalyzed the first industrial revolution. This transformation
highlighted for the first time how the integration of scientific innovation and technological
change can dramatically increase productivity. Its effects persist to this day. In the 21st
century, advances in experimental techniques for controlling individual quantum states have
triggered the second quantum revolution~\citep{10.1098/rsta.2003.1227}. This revolution aims to leverage quantum properties
for quantum technologies and necessitates extending thermodynamics into the quantum realm,
thereby giving rise to the emerging discipline of quantum thermodynamics. Physicists have
extended the thermodynamic laws, originally established in the 18th century through
experimental observations and empirical regularities, to microscopic systems with a finite
number of degrees of freedom. They investigate whether these traditional laws remain valid
under quantum mechanics and far-from-equilibrium conditions. Furthermore, they examine whether
fundamental equilibrium concepts in classical thermodynamics, such as temperature, entropy,
heat, and work, require modification or expansion~\cite{RePEc:nat:nature:v:604:y:2022:i:7904:d:10.1038_d41586-022-00869-y,PhysRevE.93.022131,PhysRevLett.102.210401,RevModPhys.81.1665,PhysRevLett.121.040602,sjvr-fdvh}. Quantum thermodynamics aims to
reconstruct the theoretical framework of thermodynamics from the bottom up. It seeks to
understand and reformulate the relationships among energy, information, and entropy from a
quantum mechanical perspective, thereby reshaping many a priori assumptions of classical
thermodynamics. As an interdisciplinary field combining quantum physics, thermodynamics, energy
science, and information science, it has rapidly become a focal point of contemporary research.

From an application perspective, quantum thermodynamics provides a source of fundamental
innovation for a new industrial revolution and constitutes a vital component of quantum
technology. The invention of the steam engine, based on classical thermodynamics, spurred the
first industrial revolution, and its heat engine architecture and efficiency principles still
dominate today's energy landscape. Within the framework of classical thermodynamics, the energy
conversion efficiency of heat engines is constrained by the Carnot limit. This limit,
guaranteed by the second law of thermodynamics, cannot be surpassed through classical control
methods. This limit constrains the energy conversion efficiency of the various heat engines in
use today. However, research indicates that within the framework of quantum thermodynamics,
quantum coherence allows work extraction from a single heat source, thereby transcending the
limitations of the second law of thermodynamics~\cite{doi:10.1126/science.1078955}. By leveraging quantum resources, such as
quantum squeezing or quantum coherence, researchers can surpass the Carnot limit. This enables
the design of quantum heat engines with performance superior to that of their classical
counterparts~\cite{doi:10.1126/science.1078955,PhysRevLett.112.030602,PhysRevX.7.031044}, leading to transformative improvements in energy conversion and utilization
efficiency. Therefore, given the growing global demand for energy, the significance of quantum
thermodynamics to energy science is evident.

Quantum thermodynamics is an emerging interdisciplinary field integrating thermodynamics,
quantum mechanics, energy science, and information science. Its findings hold substantial value
for both fundamental theory and practical applications. Theoretically, these results deepen and
update our understanding of traditional thermodynamic laws, which are based on equilibrium
states. They provide an objective basis for thermodynamics, which previously relied on many
subjective a priori assumptions, by offering insights from a microscopic perspective.
Practically, findings in quantum thermodynamics can be applied to the design and optimization
of quantum heat engines and quantum batteries with higher energy conversion efficiency~\cite{RevModPhys.96.031001}.
These findings provide a basis for innovations that could transform energy use and conversion.

\section{Nonequilibrium Dynamics and Quantum Thermalization}\label{sec:sec2}

Nonequilibrium dynamics describes how a physical system relaxes to equilibrium. Classical
thermodynamics and statistical physics are based on the ergodic hypothesis. This hypothesis
posits that the observation time for a physical system is much longer than its relaxation time
to equilibrium. Consequently, the time average of an observed physical quantity is considered
equivalent to the ensemble average over a distribution function in equilibrium, thereby
establishing ensemble theory~\cite{DAlessio03052016,annurev-conmatphys-031214-014726}. Re-examining the physical basis of ensemble
theory---specifically, the conditions for the validity of the ergodic hypothesis---from the
perspective of microscopic system dynamics represents a major research frontier in quantum
thermodynamics. In this section, we use the nonequilibrium dynamics of open quantum systems to
investigate the conditions under which canonical thermalization, traditionally based on the
ergodic hypothesis, holds.

Consider a composite quantum system consisting of a quantum system coupled to an external
environment, with a Hamiltonian given by
\begin{equation}
\hat{H}=\hat{H}_\text{S}+\hat{H}_\text{E}+\hat{H}_\text{I},\label{tothm}
\end{equation}
where $\hat{H}_\text{S}$, $\hat{H}_\text{E}$, and $\hat{H}_\text{I
}$ denote the Hamiltonians of the open quantum system, the environment, and
their interaction, respectively. We consider energy exchange between the system and the
environment, so $[\hat{H}_\text{S/E},\hat{H}_\text{I}]\neq0$. Specifically, we model the system as a quantum harmonic oscillator and the
environment as a reservoir of harmonic oscillators with infinitely many modes. Energy exchange
occurs between them, and the Hamiltonian is given by
\begin{eqnarray}
\hat{H}_\text{S}&=&\hbar\omega_0\hat{a}^\dag\hat{a},\label{hss}\\
\hat{H}_\text{E}&=&\sum_k\hbar\omega_k\hat{b}^\dag_k\hat{b}_k,\label{hee}\\
\hat{H}_\text{I}&=&\sum_k\hbar(g_k\hat{a}^\dag\hat{b}_k+\text{H.c.}),\label{hintc}
\end{eqnarray}
where $\omega_0$ and $\hat{a}$ denote the frequency and annihilation operator of the system harmonic
oscillator, respectively. The quantities $\omega_k$ and $\hat{b}_k$ represent the frequency and annihilation
operator of the $k$th harmonic oscillator mode of the environment, and $g_k$ is its coupling
strength to the system. In the nonequilibrium dynamics of open systems, the system--environment
coupling strength $g_k$ is further characterized by the spectral density $J(\omega)$, which is defined as
\begin{equation}
    J(\omega)=\sum_k|g_k|^2\delta(\omega-\omega_k)\equiv \eta\omega(\omega/\omega_c)^{s-1}\exp(-\omega/\omega_c),\label{spctrd}
\end{equation}
where $\eta$ is the dimensionless coupling constant, $\omega_c$ is the cutoff frequency, and $s$ is the
spectral exponent. Here, $s=1$ denotes an Ohmic spectrum, $0<s<1$ denotes a sub-Ohmic spectrum, and
$s>1$ denotes a super-Ohmic spectrum.

We investigate how an open system relaxes to a steady state under the influence of an
environment in thermal equilibrium. Therefore, the initial state of the environment is a Gibbs
state, and the density matrix of the composite system at the initial time is
\begin{equation}
    \rho_\text{tot}(0)=\rho(0)\otimes {\exp(-\beta\hat{H}_\text{E})\over Z},\label{init}
\end{equation}
where $Z=\text{Tr}_\text{E}[\exp(-\beta\hat{H}_\text{E})]$ denotes the partition function of the environment and $\beta={1\over k_B T}$. In the interaction
picture, the dynamics of the composite system obey the quantum Liouville equation
\begin{equation}
    {\mathrm{d}\tilde \rho_\text{tot}(t)\over\mathrm{d}t}={1\over i\hbar}[\hat{\tilde H}_\text{I}(t),{\tilde \rho}_\text{tot}(t)],\label{lveq}
\end{equation}
where $\tilde{\bullet}=\exp[{i\over\hbar}(\hat{H}_\text{S}+\hat{H}_\text{E})t]\bullet\exp[-{i\over\hbar}(\hat{H}_\text{S}+\hat{H}_\text{E})t]$.

\subsection{Weak-coupling regime}

Substituting the formal solution of Eq.~\eqref{lveq}, $\tilde{\rho}_\text{tot}(t)=\rho_\text{tot}(0)+{1\over i\hbar}\int_0^t\mathrm{d}\tau[\hat{\tilde H}_\text{I}(\tau),{\tilde \rho}_\text{tot}(\tau)] $, into Eq.~\eqref{lveq} and taking the trace over the
environmental degrees of freedom yields
\begin{equation}
    {\mathrm{d}\tilde \rho(t)\over\mathrm{d}t}={1\over i\hbar}\text{Tr}_\text{E}[\hat{\tilde H}_\text{I}(t),{\tilde \rho}_\text{tot}(0)]-{1\over\hbar^2}\int_0^t\mathrm{d}\tau\text{Tr}_\text{E}[\hat{\tilde H}_\text{I}(t),[\hat{\tilde H}_\text{I}(\tau),{\tilde \rho}_\text{tot}(\tau)]],\label{inyy}
\end{equation}
where $\tilde \rho(t)=\text{Tr}_\text{E}[{\tilde \rho}_\text{tot}(t)]$ denotes the reduced density matrix of the system. Under the initial condition~\eqref{init}, the
first term on the right-hand side of Eq.~\eqref{inyy} vanishes. Furthermore, we assume that the coupling
between the system and the environment is extremely weak, thereby allowing the following
approximations.

\begin{enumerate}
    \item \emph{Born approximation.} The environment is assumed to remain in its initial state,
        so that $\tilde{\rho}_\text{tot}(\tau)\simeq\tilde{\rho}(\tau)\otimes{\exp(-\beta\hat{H}_\text{E})\over Z}$.
    \item \emph{First Markovian approximation.} This approximation neglects the memory effects of the system and
        assumes that the rate of change of its state depends solely on its current state. Thus,
        in the integral on the right-hand side of Eq.~\eqref{inyy}, one takes $\tilde{\rho}(\tau)\simeq \tilde{\rho}(t)$. Equation~\eqref{inyy} becomes
\begin{equation}
    {\mathrm{d}\tilde \rho(t)\over\mathrm{d}t}=-{1\over\hbar^2}\int_0^t\mathrm{d}\tau\text{Tr}_\text{E}[\hat{\tilde H}_\text{I}(t),[\hat{\tilde H}_\text{I}(t-\tau),\tilde{\rho}(t)\otimes{\exp(-\beta\hat{H}_\text{E})\over Z}]],\label{intt}
\end{equation}
where the substitution $\tau\rightarrow t-\tau$ has been made.
    \item \emph{Second Markovian approximation.} The integration variable $\tau$ in Eq.~\eqref{intt}
        characterizes the environmental correlation time. When this time scale is much smaller
        than the characteristic time scale of the system, the integrand is nonzero only within
        an extremely small time interval. Therefore, the upper limit of the integral in Eq.~\eqref{intt}
        can be extended to infinity, i.e., $\int_0^t\mathrm{d}\tau\simeq \int_0^\infty\mathrm{d}\tau$, yielding
\begin{equation}
    {\mathrm{d}\tilde \rho(t)\over\mathrm{d}t}=-{1\over\hbar^2}\int_0^\infty\mathrm{d}\tau\text{Tr}_\text{E}[\hat{\tilde H}_\text{I}(t),[\hat{\tilde H}_\text{I}(t-\tau),\tilde{\rho}(t)\otimes{\exp(-\beta\hat{H}_\text{E})\over Z}]],\label{inzz}
\end{equation}
which is precisely the master equation describing the nonequilibrium evolution of open quantum
systems under the Born--Markov approximation~\cite{10.1063/1.5115323}.
\end{enumerate}

Substituting Eqs.~\eqref{hss}, \eqref{hee}, and \eqref{hintc} into Eq.~\eqref{inzz} and returning to the Schr{\"o}dinger picture
yields the master equation for the dissipative quantum harmonic oscillator
\begin{eqnarray}
    {\mathrm{d}\rho(t)\over\mathrm{d}t}&=&-i(\omega_0+\Delta)[\hat{a}^\dag\hat{a},\rho(t)]+\kappa\bar{n}_0[2\hat{a}^\dag\rho(t)\hat{a}-\hat{a}\hat{a}^\dag\rho(t)-\rho(t)\hat{a}\hat{a}^\dag]\nonumber\\
    &&+\kappa(\bar{n}_0+1)[2\hat{a}\rho(t)\hat{a}^\dag-\hat{a}^\dag\hat{a}\rho(t)-\rho(t)\hat{a}^\dag\hat{a}],\label{mast}
\end{eqnarray}
where $\kappa=\pi\sum_k|g_k|^2\delta(\omega_k-\omega_0)$ denotes the decay rate, $\Delta=\mathcal{P}\sum_k{|g_k|^2\over\omega_0-\omega_k }$ represents the frequency shift, $\bar{n}_0=[\exp(\beta\hbar\omega_0)-1]^{-1}$ is the average
thermal excitation number determined jointly by the system frequency and the temperature of the
environment, and $\mathcal{P}$ indicates the Cauchy principal value. The first term on the right-hand
side of Eq.~\eqref{mast} represents unitary evolution, which is reversible. The second and third terms,
which are of Lindblad form, describe the nonunitary and irreversible evolution of the system
caused by the environment. This irreversible evolution corresponds to the nonequilibrium
relaxation process. It can be shown that, regardless of the initial state $\rho(0)$ of the harmonic
oscillator, Eq.~\eqref{mast} possesses a unique long-time steady-state solution under these irreversible
dynamics
\begin{eqnarray}
    \lim_{t\rightarrow \infty}\rho(t)=\sum_{n=0}^\infty{\bar{n}_0^n\over (1+\bar{n}_0)^{n+1}}|n\rangle\langle n|={\exp(-\beta\hat{H}_\text{S})\over Z_\text{S}},\label{gbst}
\end{eqnarray}
where $Z_\text{S}=\text{Tr}_\text{S}[\exp(-\beta\hat{H}_\text{S})]$. Equation~\eqref{gbst} represents the Gibbs thermal equilibrium state. The system undergoes
thermalization to the environmental temperature only when it resides in this state. The
microscopic dynamics thus show that an open quantum system weakly coupled to an environment in
thermal equilibrium relaxes to a Gibbs thermal equilibrium state at the initial environmental
temperature. This outcome aligns with the canonical ensemble results of traditional
thermodynamics and statistical physics, which are based on the ergodic hypothesis. It indicates
that the ergodic hypothesis and the Born--Markov approximation yield identical physical
consequences. Thus, this finding provides a basis for the validity of the ergodic hypothesis
from the perspective of nonequilibrium dynamics~\cite{Gallavotti2016}.

\subsection{Strong-coupling regime}\label{noneqther}

In the strong-coupling regime, where the Born--Markov approximation fails, one can derive the
exact master equation for a quantum harmonic oscillator using the Feynman--Vernon path-integral
influence functional in the coherent state representation~\cite{PhysRevE.90.022122}
\begin{eqnarray}
{\mathrm{d}\rho(t)\over\mathrm{d}t}&=&i\Omega_t[\rho(t),\hat{a}^{\dagger}\hat{a}]+{\gamma_t^{\beta}}[2\hat{a}^\dag\rho(t)\hat{a}-\hat{a}\hat{a}^\dag\rho(t)-\rho(t)\hat{a}\hat{a}^\dag]\nonumber\\
&&+\big{[}{\gamma_t^{\beta}}+\gamma_t\big{]}[2\hat{a}\rho(t)\hat{a}^\dag-\hat{a}^\dag\hat{a}\rho(t)-\rho(t)\hat{a}^\dag\hat{a}],\label{eq:eq4}
\end{eqnarray}
where $\Omega_t=-\text{Im}[\dot{u}(t)/u(t)]$ denotes the renormalized frequency, while $\gamma_t=-\text{Re}[\dot{u}(t)/u(t)]$ and $\gamma_t^{\beta}=\dot{v}(t)/2+v(t)\gamma_t$ represent the dissipation and
noise coefficients, respectively. The functions $u(t)$ and $v(t)$ satisfy
\begin{eqnarray}
\dot{u}(t)+i\omega_{0}u(t)+\int_{0}^{t}\mathrm{d} t_1 f(t-t_1)u(t_1)=0,\label{eq:eq5}\\
v(t)=\int_{0}^{t}\mathrm{d}t_{1}\int_{0}^{t}\mathrm{d}t_{2}u^{*}(t_{1})\nu(t_{1}-t_{2})u(t_{2}),\label{eq:eq6}
\end{eqnarray}
where $u(0)=1$, $f(t)=\int_{0}^{\infty}\mathrm{d}\omega J(\omega)e^{-i\omega t}$, and $\nu(t)=\int_{0}^{\infty}\mathrm{d}\omega {J(\omega)e^{-i\omega t}\over e^{\beta\hbar\omega}-1}$.

In the coherent state representation, the density matrix of the system can be expanded as $\rho (t)=\int \mathrm{d}\mu
(\alpha _{f})\mathrm{d}\mu (\alpha _{f}^{\prime })\rho (\bar{\alpha}_{f},\alpha
_{f}^{\prime };t)|\alpha _{f}\rangle \langle \bar{\alpha}_{f}^{\prime }|$.
The solution to Eq.~\eqref{eq:eq4} can be expressed as
\begin{eqnarray}
\rho (\bar{\alpha}_{f},\alpha _{f}^{\prime };t)=\int \mathrm{d}\mu (\alpha_{i})\mathrm{d}\mu (\alpha _{i}^{\prime })\mathcal{J}(\bar{\alpha}_{f},\alpha_{f}^{\prime };t|\bar{\alpha}_{i}^{\prime },\alpha _{i};0) \rho (\bar{\alpha}_{i},\alpha _{i}^{\prime };0),  \label{timeevo}
\end{eqnarray}
where $\rho (\bar{\alpha}_{f},\alpha _{f}^{\prime };t)\equiv \langle \bar{\alpha}_{f}|\rho \left( t\right) |\alpha _{f}^{\prime }\rangle $ and $\rho (\bar{\alpha}_{i},\alpha _{i}^{\prime };0)=\langle \bar{\alpha}_{i}|\rho(0)|\alpha _{i}^{\prime }\rangle$. We employ the unnormalized coherent states $|\alpha \rangle =e^{\alpha \hat{a}^{\dag }}|0\rangle $, which satisfy the
completeness relation $\int \rm{d}\mu(\alpha)|\alpha\rangle\langle\alpha|=1$ with the integration measure $\mathrm{d}\mu (\alpha )=e^{-|\alpha |^{2}}\mathrm{d}^{2}\alpha /\pi $. The propagator $\mathcal{J}(\bar{\alpha}_{f},\alpha _{f}^{\prime };t|\bar{\alpha}_{i}^{\prime },\alpha _{i};0)$ takes the form
\begin{eqnarray}
&&\mathcal{J}(\bar{\alpha}_{f},\alpha _{f}^{\prime };t|\bar{\alpha}_{i}^{\prime },\alpha _{i};0)=M(t)\exp \{J_{1}(t)\bar{\alpha}_{f}\alpha _{i}\nonumber \\
&&~~~+J_{2}\left( t\right) \bar{\alpha}_{f}\alpha _{f}^{\prime}-[J_{3}\left( t\right) -1]\bar{\alpha}_{i}^{\prime }\alpha _{i}+J_{1}^{\ast}(t)\bar{\alpha}_{i}^{\prime }\alpha _{f}^{\prime }\},~~~~  \label{prord}
\end{eqnarray}
where
\begin{eqnarray}
M(t) &=&[1+v(t)]^{-1},~J_{1}(t)=M(t)u(t),\label{smmm} \\
J_{2}(t) &=&M(t)v(t),~J_{3}(t)=M(t)|u(t)|^{2}.\label{smjj}
\end{eqnarray}

Comparing the exact non-Markovian master equation~\eqref{eq:eq4} with the Born--Markov master equation~\eqref{mast}
reveals that both share the same Lindblad structure. All non-Markovian effects are carried by
the time-dependent coefficients in Eq.~\eqref{eq:eq4}. These coefficients are determined by Eqs.~\eqref{eq:eq5} and
\eqref{eq:eq6}, where the convolution explicitly reflects the non-Markovian memory effect. In the
weak-coupling limit, applying the Born--Markov approximation to Eqs.~\eqref{eq:eq5} and \eqref{eq:eq6} neglects this
memory effect. This yields $u_\text{BMA}(t)\simeq e^{-\kappa \tau-i[\omega_{0}+\Delta(\omega_{0})]t}$ and $v_\text{BMA}(t)\simeq\bar{n}_0(1-e^{-2\kappa t})$, where $\kappa=\pi J(\omega_{0})$ and $\Delta(\omega_{0})=\mathcal{P}\int_{0}^{\infty}\frac{J(\omega)}{\omega_{0}-\omega}\mathrm{d}\omega$. Under these conditions, the master
equation~\eqref{eq:eq4} naturally reduces to the Born--Markov master equation~\eqref{mast}. Without loss of
generality, we take the initial state of the system oscillator to be the coherent state $\rho(0)=\exp(-|\alpha_0|^2)|\alpha_0\rangle\langle \bar{\alpha}_0|$.
Substituting this into Eq.~\eqref{timeevo} and performing the Gaussian integral $\int{\mathrm{d}^2\beta\over\pi}\exp(-x|\beta|^2+y\beta+z\bar{\beta})={1\over x}\exp({yz\over x})$ (where $x>0$) yields~\cite{PhysRevApplied.17.034073}
\begin{equation}
    \rho(t)=M(t)\hat{\mathcal{D}}_t \exp[\hat{a}^\dag\hat{a}\ln J_2(t)]\hat{\mathcal{D}}_t^\dag,\label{fnrt}
\end{equation}
where $\hat{\mathcal{D}}_t =\exp[\alpha_0 u(t)\hat{a}^\dag-\alpha_0^*u^*(t)\hat{a}]$.

\begin{figure}[htbp]
    \centering
    \includegraphics[angle=-90,width=0.275\linewidth]{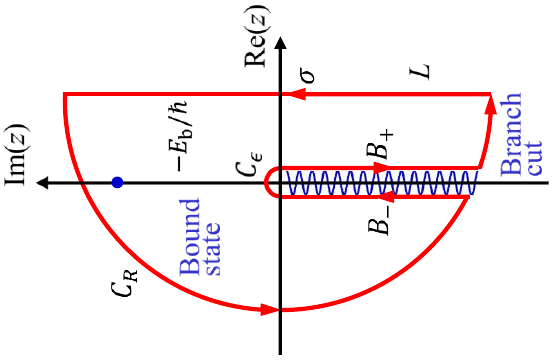}
    \caption{(a) Contour diagram in the complex plane $\text{Re}(z)$-$\text{Im}(z)$ for computing the inverse Laplace
        transform of $\tilde{u}(z)$. When $y(0)<0$, an isolated singularity forms on the positive $\text{Im}(z)$ axis at
        $-E_\text{b}/\hbar$.}
    \label{fig1}
\end{figure}

Whether $\rho(t)$ in Eq.~\eqref{fnrt} approaches the Gibbs thermal equilibrium state depends sensitively on
the behavior of $u(t)$ and $v(t)$. These functions can only be obtained by numerically solving
Eqs.~\eqref{eq:eq5} and \eqref{eq:eq6}. However, their long-time limits can be derived analytically. Applying the
Laplace transform to Eq.~\eqref{eq:eq5} yields $\tilde{u}(z)=[z+i\omega_{0}+\int_0^\infty d\omega{J(\omega)\over z+i\omega}]^{-1}$. Performing the inverse Laplace transform on $\tilde{u}(z)$ gives
$u(t)$. To evaluate the contour integral shown in Fig.~\ref{fig1}, it is necessary to determine the singularities
of $\tilde{u}(z)$ by solving
\begin{equation}\label{eq:eq9}
y(E)\equiv\omega_{0}-\int_0^\infty d\omega{J(\omega)\over\omega-E/\hbar} =E/\hbar, ~(E/\hbar=iz).
\end{equation}
Notably, Eq.~\eqref{eq:eq9} represents the eigenenergy equation for the composite system, comprising the
system and its environment, within the single-excitation subspace. To demonstrate this, we
expand the eigenstate of the composite system as $|\Phi\rangle=(x\hat{a}^{\dagger}+\sum_{k}y_{k}\hat{b}_{k}^{\dagger})|0,\{0_k\}\rangle$. Using $\hat{H}|\Phi\rangle=E|\Phi\rangle$, we find that $E$ satisfies
precisely Eq.~\eqref{eq:eq9}. This result indicates that the nonequilibrium dynamics of the open system,
characterized by $u(t)$, are entirely determined by the spectral features of the composite system
in the single-excitation subspace. This dependence is absent in the Born--Markov approximation
and accounts for the rich behavior observed in non-Markovian dynamics. The solutions to
Eq.~(\ref{eq:eq9}) correspond to the intersections of the curves $Y(E)=y(E)$ and $Y(E)= E/\hbar$, with the following
properties.

\begin{enumerate}
    \item In the region $E>0$, the function $y(E)$ is ill-defined due to the presence of
        singularities, causing it to oscillate between positive and negative infinity.
        Consequently, $y(E)$ and $E/\hbar$ intersect infinitely many times in the $E>0$ region. These
        intersections form a branch cut in the integration contour, resulting in a continuous
        eigenenergy band in the spectrum.
    \item In the region $E<0$, the function $y(E)$ decreases monotonically. It therefore intersects
        $ E/\hbar$ if and only if $y(0)<0$, at an isolated point $E_\text{b}/\hbar$. The eigenstate
        corresponding to this isolated eigenenergy is referred to as a bound state. For the Ohmic-like
        spectral density in Eq.~\eqref{spctrd}, the condition for forming a bound state is derived from
        $y(0)<0$ as $\omega_{0}<\eta\omega_c\Gamma(s)$, where $\Gamma(s)$ denotes the gamma function.
\end{enumerate}

Given these singularities, one can apply the residue theorem and contour integration to compute the
inverse Laplace transform, obtaining
\begin{eqnarray}
  u(t)=\mathcal{Z}e^{-iE_\text{b} t/\hbar}+\int_{0}^{\infty}\Theta(\omega)e^{-i\omega t}\mathrm{d}\omega, \label{ulll}
\end{eqnarray}
where $\mathcal{Z}\equiv[1+\int_0^\infty{J(\omega)\over(E_\text{b}/\hbar-\omega)^2}\rm{d}\omega]^{-1}$ denotes the residue contributed by the bound state energy $E_\text{b}$, and $\Theta(\omega)=\frac{J(\omega)}{[\omega-\omega_{0}-\Delta(\omega)]^{2}+[\pi J(\omega)]^2}$ represents the
contribution from the path $B_\pm$ in the contour integral. The second term on the right-hand side
of Eq.~\eqref{ulll} oscillates at frequencies $\omega\in[0,\infty)$. In the long-time limit, the contributions of this
continuum of oscillatory modes cancel through destructive interference. Therefore, the
long-time solutions for $u(t)$ and $v(t)$ are
\begin{eqnarray}
    \lim_{t\rightarrow\infty}u(t)&=&\left\{
\begin{array}{cc}
0, & y(0)>0 \\
\mathcal{Z}e^{-iE_\text{b}t/\hbar}, & y(0)<0%
\end{array}
\right. ,\label{uu}\\
    \lim_{t\rightarrow\infty}v(t)&=&\left\{
\begin{array}{cc}
\int_0^\infty{J(\omega)\over e^{\beta\hbar\omega}-1}\Theta(\omega)\rm{d}\omega, & y(0)>0 \\
\int_0^\infty{J(\omega)\over e^{\beta\hbar\omega}-1}\big[\Theta(\omega)+{\mathcal{Z}^2\over (\omega-E_\text{b})^2}\big]\rm{d}\omega, & y(0)<0
\end{array}
\right..\label{vv}
\end{eqnarray}
Using this result, we obtain the long-time steady state of Eq.~\eqref{fnrt}
\begin{eqnarray}
   \lim_{t\rightarrow\infty}\rho(t)=\left\{
\begin{array}{cc}
{\exp(-\beta\hat{H}_\text{S})\over Z_\text{S}},& \text{Born-Markovian approximation}\\
\sum_{n=0}^\infty {v(\infty)^n\over [1+v(\infty)]^{1+n}}|n\rangle\langle n|={\exp(-\beta_\text{eff}\hat{H}_\text{S})\over Z'_\text{S}}, & y(0)>0 \\
\text{initial-state-dependent non-Gibbs state}, & y(0)<0
\end{array}
\right.,   \label{ltst}
\end{eqnarray}
where $\beta_\text{eff}=(\hbar\omega_0)^{-1}\ln{1+v(\infty)\over v(\infty)}$.

\begin{figure}[htbp]
    \centering
    \includegraphics[width=0.5\linewidth]{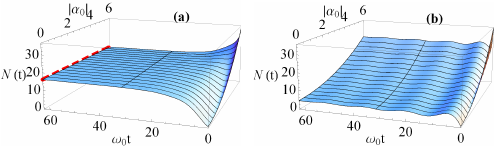}%
    \includegraphics[width=0.5\linewidth]{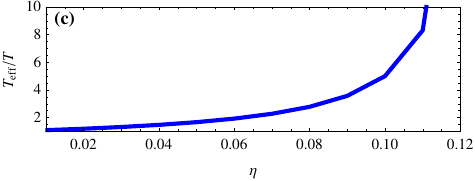}
    \caption{For different initial states $\alpha_0$, the time evolution of $N(t)=\text{Tr}_\text{S}[\hat{a}^\dag\hat{a}\rho(t)]$ is shown for (a) $\eta=0.05$
        and (b) $0.2$. The other parameters are $\beta=0.1(\hbar\omega_0)^{-1}$, $\omega_c=8.0\omega_0$, and $s=1$. The red dashed line in (a)
        is calculated from $\rho(\infty)={\exp(-\beta_\text{eff}\hat{H}_\text{S})\over Z_\text{S}'}$ and represents $N(\infty)$. (c) Variation of the steady-state
        equilibrium temperature $T_\text{eff}(t)$ with $\eta$ when no bound state is formed, where $t=100\omega_0^{-1}$. This
        figure is adapted from Ref.~\cite{PhysRevE.90.022122}.}
    \label{initcc}
\end{figure}

Figure~\ref{initcc}(a) illustrates the time evolution of the average excitation number of the harmonic
oscillator under different initial conditions in the absence of bound state formation. The
system evolves to a unique steady state independent of the initial state. This steady state
aligns with Eq.~\eqref{ltst}, represented by the red dashed line. This indicates that thermalization
occurs when no bound state forms. However, even when thermalization takes place, the
equilibrium temperature differs significantly from the initial environmental temperature $\beta$.
This thermalization temperature $\beta_\text{eff}$ is jointly determined by the system frequency and the
spectral density, as shown in Fig.~\ref{initcc}(c). Figure~\ref{initcc}(b) presents the time evolution of the
average excitation number of the harmonic oscillator under different initial conditions when a
bound state forms. The steady state exhibits clear dependence on the initial state. This
demonstrates that the steady state is not a Gibbs thermal equilibrium state. Instead, the
system evolves into a nonequilibrium quantum state. Consequently, the formation of
bound states invalidates Gibbs thermalization.

This steady state is obtained by solving the dynamics exactly for the given initial state. It
applies to specific dynamical processes and certain classes of initial states. Due to the
effect of bound states, the steady state retains information about the initial state of the
system. In contrast, the steady state derived using the Hamiltonian of mean force is obtained
by performing a partial trace over the Gibbs state of the total system--environment
composite~\cite{PhysRevLett.102.210401}. This method presupposes the ergodic hypothesis. It applies when the
system--environment composite is in contact with a hypothetical external heat bath and has
reached global thermal equilibrium.

This section elucidates the microscopic mechanism of quantum thermalization based on open
quantum harmonic oscillator systems. We find that thermalization predicted by the ergodic
hypothesis holds under the Born--Markov approximation. Under non-Markovian nonequilibrium
dynamics, however, the thermalization of an open quantum system depends sensitively on the
energy spectrum of the composite system formed by the system and its environment. When the
energy spectrum contains only continuous bands, the system undergoes thermalization. In this
case, the equilibrium temperature depends on the initial temperature of the environment, the
system parameters, and the spectral density. Once an isolated bound state exists in the energy
spectrum alongside the continuous bands, the open system fails to thermalize. These results
define the scope of validity for the ergodic hypothesis from the perspective of nonequilibrium
dynamics in microscopic systems.

\section{Quantum Fluctuation Theorems}\label{sec:sec3}

According to the principles of quantum thermodynamics, thermodynamic quantities such as energy,
information, and entropy fluctuate randomly far from equilibrium. These fluctuations arise from
thermal fluctuations, quantum fluctuations, and nonequilibrium relaxation. Consequently, these
quantities cannot be described by deterministic methods as in traditional equilibrium
thermodynamics. Their description requires probability distribution functions. Studies have
revealed deterministic identities that relate the statistics of these fluctuating quantities
far from equilibrium to the equilibrium properties of the system. These identities constitute
the fluctuation theorems in quantum thermodynamics. By revealing the necessary connection
between the randomness of quantum thermodynamic quantities in nonequilibrium states and their
determinism in equilibrium states, these theorems represent a milestone in the development of
quantum thermodynamics~\cite{RevModPhys.83.771}.

\subsection{Quantum fluctuation theorem for energy exchange and heat}

Consider the Hamiltonian for an open quantum system coupled to its environment, given by $\hat{H}=\hat{H}_{\text{S}}+\hat{H}_{\text{E}}+\hat{H}_{\text{I}}$.
The energy exchange between the quantum system and the environment is defined as $\mathcal{Q}_{l'l}=E_{l'}-E_{l}$. Here,
$E_{l}$ and $E_{l'}$ denote the energy eigenvalues obtained at times $t=0$ and $t=\tau$, respectively, by
measuring $\hat{H}_\text{S}$. Their corresponding probabilities are $P_{l}(0)=\langle l|\rho(0)|l\rangle$ and $P_{l'l}(\tau)=\text{Tr}[|l'\rangle\langle l'|\hat{U}(\tau)|l\rangle\langle l|\otimes\rho_{\text{E}}(0)\hat{U}^{\dagger}(\tau)]$. Here, $\hat{U}(\tau)=e^{-i\hat{H}\tau/\hbar}$ represents the
evolution operator of the composite system. The probability distribution for quantum energy
exchange is thus given by~\cite{PhysRevLett.133.050401}
\begin{equation}\mathcal{P}_\tau(\mathcal{Q})\equiv\sum_{l'l}P_{l'l}(\tau)P_{l}(0)\delta(\mathcal{Q}-\mathcal{Q}_{l'l}).\label{htdst}
\end{equation}
Its generalized Fourier transform, $\chi_{\tau}(\xi)=\int \mathrm{d}\mathcal{Q}e^{\xi \mathcal{Q}}\mathcal{P}_\tau(\mathcal{Q})$, is called the characteristic function of quantum energy exchange.
The mean energy exchange and its higher-order moments at any time can be calculated using $\langle\mathcal{Q}^n(\tau)\rangle={{\rm d}^n\chi_\tau(\xi)\over {\rm d}\xi^n} |_{\xi=0}$.

\begin{figure}[htbp]
    \centering
    \includegraphics[width=0.55\linewidth]{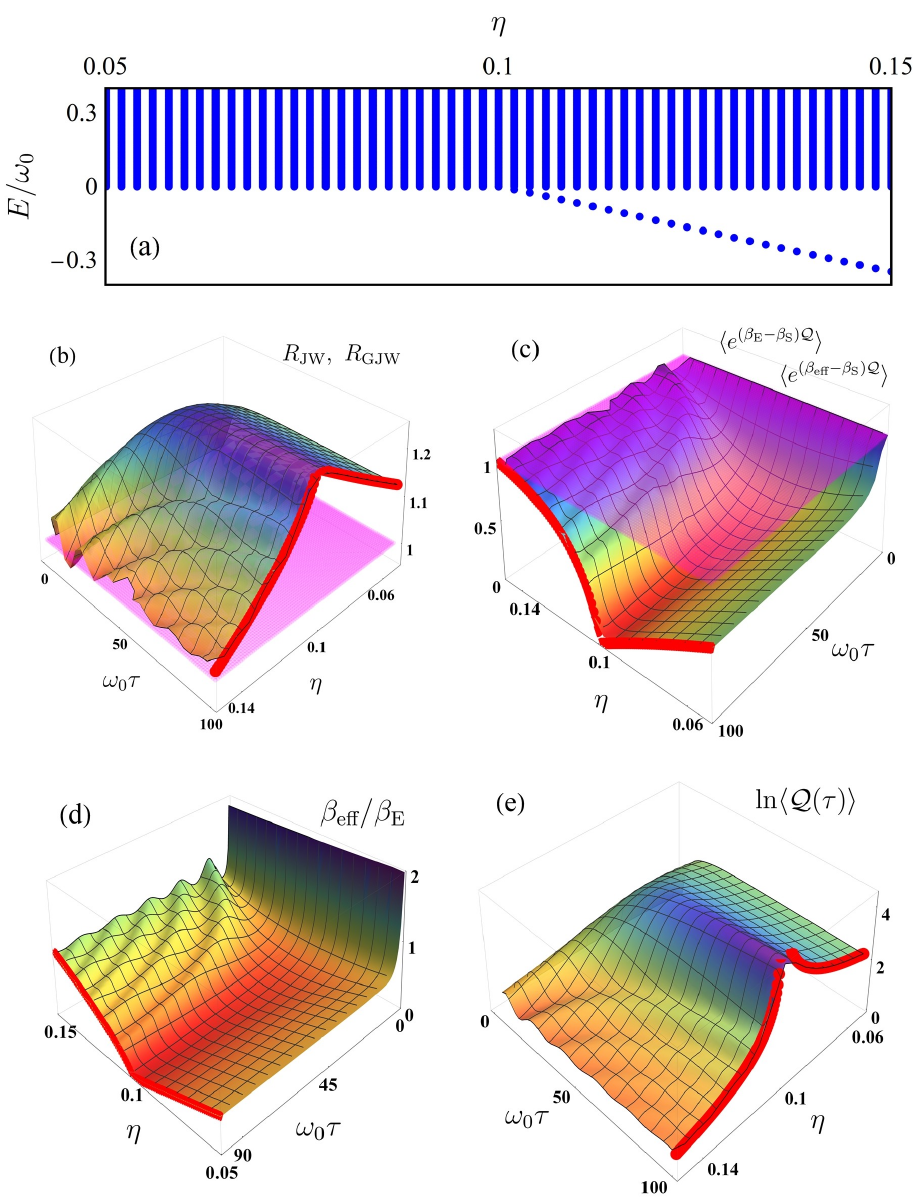}
    \caption{(a) Energy spectrum of the composite system. (b) For $\xi=2.25$ and different values of
        $\eta$, the evolution of $R_{\text{JW}}(\xi)\equiv\chi_{\tau}(\beta_{\text{E}}-\beta_{\text{S}}-\xi)/\chi_\tau(\xi)$ (rainbow surface) and $R_{\text{GJW}}(\xi)\equiv\chi_{\tau}[\beta_{\text{eff}}(\tau)-\beta_{\text{S}}-\xi]/\chi_\tau(\xi)$ (purple plane). (c) For
        different values of $\eta$, the evolution of $\langle e^{(\beta_{\text{E}}-\beta_{\text{S}})\mathcal{Q}}\rangle$ (rainbow surface) and $\langle e^{[\beta_{\text{eff}}(\tau)-\beta_{\text{S}}]\mathcal{Q}}\rangle$ (purple
        plane). For different values of $\eta$, panels (d) and (e) show the evolution of $\beta_\text{eff}(\tau)$ and
        the average energy exchange $\langle\mathcal{Q}(\tau)\rangle$, respectively. The parameters are $s=1$, $\omega_{c}=10\omega_{0}$, $\beta_{\text{S}}=1.2\omega_{0}^{-1}$,
        and $\beta_{\text{E}}=0.2\omega_{0}^{-1}$. This figure is adapted from Ref.~\cite{PhysRevLett.133.050401}.}
    \label{fig:fig2}
\end{figure}

Consider a quantum harmonic oscillator as the open system. The oscillator and its environment
are initially in Gibbs thermal states at different temperatures, i.e., $\rho_\text{tot}(0)={\exp(-\beta_\text{S}\hat{H}_\text{S})\over Z_\text{S}}\otimes {\exp(-\beta_\text{E}\hat{H}_\text{E})\over Z_\text{E}}$. At the initial
time, a measurement of $\hat{H}_\text{S}$ yields $E_l=l\hbar\omega_0$ with probability $P_l(0)={e^{-\beta_\text{S}E_l}\over Z_\text{S}}$. Consequently, the initial state
of the system instantaneously collapses to
\begin{equation}\rho(0)=|l\rangle\langle l|.\label{intst}\end{equation}
Subsequently, the system undergoes nonunitary time evolution under the influence of the environment, as governed by the master equation~\eqref{eq:eq4}. At time $t=\tau$, a measurement of $\hat{H}_\text{S}$ yields the energy $E_{l'}=l'\hbar\omega_0$
with probability $P_{l'l}(\tau)=\langle l'|\rho(\tau)|l'\rangle$, where $\rho(\tau)$ denotes the solution to the master equation~\eqref{eq:eq4} subject to
the initial condition~\eqref{intst}, evaluated at time $\tau$. Substituting the coherent state
representation of the initial state from Eq.~\eqref{intst}, given by $\rho(\bar{\alpha}_i,\alpha_i';0)=(\bar{\alpha}_i\alpha_i')/l!$, into Eq.~\eqref{timeevo} and performing
the Gaussian integration yields
\begin{eqnarray}
    \rho(\bar{\alpha}_f,\alpha_f';\tau)=M(\tau)[1-J_3(\tau)]^le^{J_{2}\left( \tau\right) \bar{\alpha}_{f}\alpha
_{f}^{\prime }}\sum_{m=0}^{l}\frac{C_{l}^{m}}{m!}[\frac{|J_1(\tau)|^{2}}{%
1-J_{3}(\tau)}]^{m}(\bar{\alpha}_{f}\alpha _{f}^{\prime })^{m}.
\end{eqnarray}
Here, $J_i(\tau)$ and $M(\tau)$ are defined in Eq.~\eqref{smjj}. For the initial state $|l\rangle$, the probability of
finding the system at time $\tau$ in state $|l'\rangle$ is given by
\begin{eqnarray}
    P_{l'l}(\tau)&=&\int \mathrm{d}\mu
(\alpha _{f})\mathrm{d}\mu (\alpha _{f}^{\prime })\rho (\bar{\alpha}_{f},\alpha
_{f}^{\prime };\tau)\langle l'|\alpha _{f}\rangle \langle \bar{\alpha}_{f}^{\prime }|l'\rangle\nonumber\\
&=&M(t)J_{2}(\tau)^{l^{\prime
}}[1-J_{3}(\tau)]^{l}\sum_{m=0}^{\min(l,l')}C_{l}^{m}C_{l^{\prime }}^{m}[\frac{|J_{1}(\tau)|^{2}}{[1-J_{3}(\tau)]J_{2}(\tau)}]^{m}.~~~~
\end{eqnarray}
Similarly, for the initial state $|l'\rangle$, the probability of finding the system at time $\tau$ in
state $|l\rangle$ is $P_{ll'}(\tau)$. We find that
\begin{eqnarray}
    {P_{l'l}(\tau)\over P_{ll'}(\tau)}=\Big[{1-J_3(\tau)\over J_2(\tau)}\Big]^{l-l'}=\Big[1+{1-|u(\tau)|^2\over v(\tau)}\Big]^{l-l'}\equiv e^{-\beta_\text{eff}(\tau)(E_{l'}-E_l)},~\label{dtbl}
\end{eqnarray}
where we have introduced the dynamical effective temperature $\beta_\text{eff}(\tau)=(\hbar\omega_0)^{-1}\ln[1+{1-|u(\tau)|^2\over v(\tau)}]$. This parameter ensures that
the system satisfies the generalized detailed balance condition, as shown in Eq.~\eqref{dtbl},
throughout the entire nonequilibrium dynamical process. This condition is crucial for
establishing the quantum fluctuation theorem for energy exchange described below.

Substituting Eq.~\eqref{htdst} into $\chi_{\tau}(\xi)$ yields
\begin{eqnarray}
\chi_{\tau}(\xi)=\sum_{l',l}P_{l'l}(\tau)P_{l}(0)e^{\xi\omega_{0}(l'-l)}.\label{eq:eqs4}
\end{eqnarray}
Substituting Eq.~\eqref{dtbl} into Eq.~\eqref{eq:eqs4} and using $P_{l}(0)=e^{\beta_\text{S}\omega_0(l'-l)}P_{l'}(0)$ yields
\begin{eqnarray}
\chi_{\tau}(\xi)=\sum_{l',l}P_{ll'}(\tau)P_{l'}(0)e^{[\beta_{\text{eff}}(\tau)-\beta_{\text{S}}-\xi]\omega_{0}(l-l')}=\chi_{\tau}[\beta_{\text{eff}}(\tau)-\beta_{\text{S}}-\xi].\label{smsmt}
\end{eqnarray}
Equation~\eqref{smsmt} is a direct consequence of the generalized detailed balance condition~\eqref{dtbl}.
Applying Eq.~(\ref{smsmt}) to $\chi_\tau(\xi)=\int \mathrm{d}\mathcal{Q} e^{\xi\mathcal{Q}}\mathcal{P}_\tau(\mathcal{Q})$ immediately yields
\begin{equation}
    {\mathcal{P}_\tau(-\mathcal{Q})\over \mathcal{P}_\tau(\mathcal{Q})}=e^{[\beta_\text{eff}(\tau)-\beta_\text{S}]\mathcal{Q}}.\label{symt}
\end{equation}
Averaging both sides with respect to the probability distribution $\mathcal{P}_\tau(\mathcal{Q})$ by integrating over $\mathcal{Q}$
and using $\int \rm{d}\mathcal{Q}\mathcal{P}_\tau(\mathcal{Q})=1$ yields
\begin{equation}
    \langle e^{[\beta_\text{eff}(\tau)-\beta_\text{S}]\mathcal{Q}}\rangle\equiv\int \rm{d}\mathcal{Q}\mathcal{P}_\tau(\mathcal{Q})e^{[\beta_\text{eff}(\tau)-\beta_\text{S}]\mathcal{Q}}=1,\label{ean}
\end{equation}
which constitutes the quantum fluctuation theorem for energy exchange in non-Markovian dynamics
at arbitrary system--environment coupling strengths.

In the weak-coupling limit, replacing $u(\tau)$ and $v(\tau)$ with their Born--Markov approximations,
$u_\text{BMA}(\tau)\simeq e^{-\kappa \tau-i[\omega_{0}+\Delta(\omega_{0})]\tau}$ and $v_\text{BMA}(\tau)\simeq\bar{n}_0(1-e^{-2\kappa \tau})$, respectively, yields $\beta_\text{eff}(\tau)=\beta_\text{E}$. Under these conditions, Eq.~\eqref{ean} reduces to the
Jarzynski--W\'{o}jcik equality for the quantum fluctuation theorem of heat exchange, $\langle e^{(\beta_\text{E}-\beta_\text{S})\mathcal{Q}}\rangle=1$~\cite{PhysRevLett.92.230602}.

The energy spectrum of the composite system in Fig.~\ref{fig:fig2}(a) indicates that a bound state forms
when the coupling constant satisfies $\eta>0.1$. As shown in Fig.~\ref{fig:fig2}(b), for the randomly chosen
value $\xi=2.25$, the ratio $R_\text{JW}(\xi)\equiv \chi_\tau(\beta_\text{E}-\beta_\text{S}-\xi)/\chi_\tau(\xi)$ consistently deviates from unity throughout the time evolution
across the entire parameter space. This deviation is most pronounced at the critical point for
bound state formation, as illustrated by the surface in Fig.~\ref{fig:fig2}(c). These results demonstrate
that the traditional detailed balance condition is violated under non-Markovian dynamics. In
contrast, $R_\text{GJW}\equiv \chi_\tau[\beta_\text{eff}(\tau)-\beta_\text{S}-\xi]/\chi_\tau(\xi)$ remains equal to unity. This finding indicates that introducing the dynamical
effective temperature $\beta_\text{eff}(\tau)$ establishes a new generalized detailed balance condition.
Consequently, energy exchange adheres to the generalized quantum fluctuation theorem, as
depicted by the plane in Fig.~\ref{fig:fig2}(c). Figures~\ref{fig:fig2}(d) and \ref{fig:fig2}(e) present the behaviors of $\beta_\text{eff}(\tau)$
and the average energy exchange $\langle\mathcal{Q}(\tau)\rangle$, respectively. Both quantities exhibit strong dependence
on system parameters, differing significantly from results obtained under the Born--Markov
approximation.

\subsection{Quantum fluctuation theorem for entropy production}

\begin{figure}[htbp]
    \centering
    \includegraphics[width=0.6\linewidth]{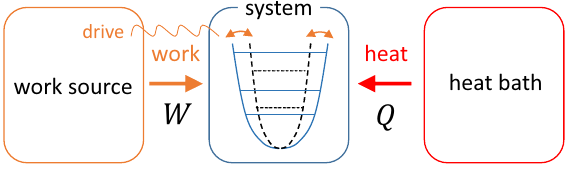}
    \caption{Schematic diagram of an open quantum system driven by an external field. The
        external field does work $W$ on the quantum system, and the environment releases heat
        $Q$ to the quantum system. This figure is adapted from Ref.~\cite{Funo2018}.}
    \label{qdft}
\end{figure}

Consider a quantum system driven by an external field and coupled to an environment in
equilibrium, as shown in Fig.~\ref{qdft}. Its Hamiltonian is
\begin{equation}
    \hat{H}(t)=\hat{H}_\text{S}(t)+\hat{H}_\text{E}+\hat{H}_\text{I}.
\end{equation}
The initial state is $\rho_\text{SE}(0)=\rho(0)\otimes \rho_\text{E}^\text{G}$, where $\rho_\text{E}^\text{G}=e^{-\beta\hat{H}_\text{E}}/\text{Tr}(e^{-\beta\hat{H}_\text{E}})$. The entropy production of the composite system is
defined as~\cite{Funo2018}
\begin{equation}
    \Sigma \equiv \Delta S-\beta Q,\label{fstl}
\end{equation}
where $\Delta S=S[\rho(\tau)]-S[\rho(0)]$ represents the change in the von Neumann entropy of the system, $S[\rho(\tau)]\equiv -\text{Tr}[\rho(\tau)\ln\rho(\tau)]$, and $Q\equiv \text{Tr}(\hat{H}_\text{E}\rho_\text{E}^\text{G})-\text{Tr}[\hat{H}_\text{E}\rho_\text{E}(\tau)]$
denotes the heat absorbed by the system from the environment. In the weak system--environment
coupling limit, one can neglect the energy change caused by the variation in the average value
of $\hat{H}_\text{I}$. In this case, the heat $Q$ equals the change in the energy of the open system minus
the work $W$ performed on it by the external field, i.e., $Q=\Delta E-W$, where $\Delta E\equiv\text{Tr}[\hat{H}_\text{S}(\tau)\rho(\tau)]-\text{Tr}[\hat{H}_\text{S}(0)\rho(0)]$. Consequently,
Eq.~\eqref{fstl} becomes
\begin{equation}
    \Sigma=\beta W-\beta\Delta \mathcal{F},\label{scdl}
\end{equation}
where $\mathcal{F}=E-\beta^{-1}S=\text{Tr}[\hat{H}_\text{S}(\tau)\rho(\tau)]-\beta^{-1}S[\rho(\tau)]$ is the nonequilibrium free energy.

Diagonalizing $\rho(0)$ gives $\rho(0)=\sum_x p_\text{S}(x,0)|\psi_\text{S}(x)\rangle\langle\psi_\text{S}(x)|$. In the two-point measurement scheme for defining nonequilibrium
quantum thermodynamic quantities, we first measure, at time $t=0$, the observables $\hat{H}_\text{S}$ and
$\hat{H}_\text{E}$. We obtain the system state \(|\psi_\text{S}(x)\rangle\) with probability \(p_\text{S}(x,0)\) and the environmental energy \(E_\text{E}(y)\) with probability \(p_\text{E}^\text{G}(y)=\langle\psi_\text{E}(y)|\rho_\text{E}^\text{G}|\psi_\text{E}(y)\rangle\). The system state collapses to $|\psi_\text{S}(x)\rangle$ after the measurement. At time $\tau$, a second measurement yields,
with probability $p_\text{S}'(x',\tau)$, the outcomes $|\psi_\text{S}'(x')\rangle$ and $E_\text{E}(y')$, where $\rho(\tau)=\sum_{x'} p'_\text{S}(x',\tau)|\psi_\text{S}'(x')\rangle\langle\psi_\text{S}'(x')|$. The stochastic entropy
production from the two measurements is
\begin{equation}
    \sigma_{z'z}=\ln p_\text{S}(x,0)-\ln p_\text{S}'(x',\tau)-\beta[E_\text{E}(y)-E_\text{E}(y')],
\end{equation}
where $z=\{x,y\}$. The probability distribution function of $ \sigma_{z'z}$ is
\begin{equation}
    P(\sigma)=\sum_{z,z'}\delta(\sigma-\sigma_{z'z})p_{z'|z}(\tau)p_\text{S}(x,0)p^G_\text{E}(y),
\end{equation}
where $p_{z'|z}(\tau)=|\langle \psi_\text{S}(x'),E_\text{E}(y')|\hat{U}(\tau)|\psi'_\text{S}(x),E_\text{E}(y)\rangle|^2$.

Conversely, suppose that the measurement yields $z'$ at the initial time and \(z\) at time \(-\tau\).  This leads to a stochastic entropy production of $\sigma_{zz'}=-\sigma_{z'z}$, with the corresponding
probability distribution function given by
\begin{eqnarray}
\tilde{P}(\sigma)=\sum_{z,z'}\delta(\sigma-\sigma_{zz'})p_{z|z'}(\tau)p_\text{S}(x';0)p^\text{G}_\text{E}(y'),
\end{eqnarray}
where, interestingly, the conditional probability satisfies
\begin{eqnarray}
p_{z|z'}(\tau)=|\langle \psi_\text{S}(x),\psi_\text{E}(y)|\hat{U}^\dag(\tau)|\psi_\text{S}(x'),E_\text{E}(y')\rangle|^2=p_{z'|z}(\tau).
\end{eqnarray}
The reversibility that follows from the unitarity of the composite system dynamics therefore
implies
\begin{eqnarray}
&&{p_{z|z'}(\tau)p_\text{S}(x';0)p^\text{G}_\text{E}(y')\over p_{z'|z}(\tau)p_\text{S}(x;0)p^\text{G}_\text{E}(y)}={p_\text{S}(x';0)\over p_\text{S}(x;0)}e^{-\beta[E_\text{E}(y')-E_\text{E}(y)]}=e^{-\sigma_{z'z}},
\end{eqnarray}
from which it readily follows that
\begin{eqnarray}
&& {\tilde{P}(-\sigma)\over P(\sigma)}=e^{-\sigma}\Rightarrow \langle e^{-\sigma}\rangle\equiv \int P(\sigma)e^{-\sigma}\mathrm{d}\sigma=1,\label{enend}
\end{eqnarray}
which is the fluctuation theorem for entropy production~\cite{PhysRevLett.107.140404}.

\subsection{Quantum fluctuation theorem for work}

For the driven open quantum system considered in the preceding subsection, it is further assumed
that the evolution is quasistatic. The initial state and the state at time $\tau$ are then the
instantaneous equilibrium states $\rho_\text{SE}(0)=\rho_\text{i}^\text{G}\otimes\rho_\text{E}^\text{G} $ and $\rho_\text{SE}(\tau)=\rho_\text{f}^\text{G}\otimes\rho_\text{E}^\text{G}
$, respectively. Under these conditions, Eq.~\eqref{scdl}
yields
\begin{equation}
    \sigma_{z'z}=\beta(w_{z'z}-\Delta\mathcal{F}_\text{S}^\text{G}),
\end{equation}
where $\Delta\mathcal{F}_\text{S}^\text{G}=\mathcal{F}_\text{f}^\text{G}-\mathcal{F}_\text{i}^\text{G}$ and $\mathcal{F}^\text{G}=-\beta^{-1}\ln\text{Tr}[e^{-\beta\hat{H}_\text{S}(t)}]$. In this case, Eq.~\eqref{enend} becomes
\begin{equation}
    \langle e^{-\beta(w-\Delta \mathcal{F}_\text{s}^G)}\rangle=1,
\end{equation}
which is the quantum fluctuation theorem for work, known as the Jarzynski equality~\cite{PhysRevLett.78.2690}.

The preceding derivation relies on the weak-coupling approximation between the system and its
environment. Establishing the quantum fluctuation theorem for work under strong-coupling
conditions is an active area of research in quantum thermodynamics~\cite{PhysRevLett.132.190401}. Reference~\cite{PhysRevLett.102.210401} assumes
that the composite system, comprising the strongly coupled system and environment, undergoes a
quasistatic thermal equilibrium process. The state is then $\rho_\text{SE}(t)={e^{-\beta\hat{H}(t)}\over Y(t)}$, where $Y(t)=\text{Tr}[e^{-\beta \hat{H}(t)}]$. Following the
reasoning of the preceding subsection, we find that the reversibility of the unitary evolution
of the composite system implies
\begin{equation}
    {P(w_\text{SE})\over \tilde{P}(-w_\text{SE})}={Y(t_f)\over Y(t_i)}e^{\beta w_\text{SE}},\label{dtb}
\end{equation}
where $w_\text{SE}=E_{\text{SE},z'}-E_{\text{SE},z}$ represents the nonequilibrium work performed on the composite system. Because the
driving force acts solely on the system, the work done on the composite system equals that done
on the open system, i.e., $w_\text{S}=w_\text{SE}$. Define
\begin{equation}
    Z_\text{S}(t)={\text{Tr}[e^{-\beta \hat{H}(t)}]\over \text{Tr}_\text{E}e^{-\beta\hat{H}_\text{E}}}={Y(t)\over Z_\text{E}},
\end{equation}
which is precisely the partition function associated with the Hamiltonian
\begin{equation}\hat{H}_\text{S}^*(t)=-\beta^{-1} \ln {\text{Tr}_\text{E}[e^{-\beta \hat{H}(t)}]\over Z_\text{E}}\label{mfhmt}
\end{equation}
known as the Hamiltonian of mean force. This Hamiltonian, $\hat{H}_\text{S}^*(t)$, plays a significant role in
strong-coupling quantum thermodynamics. Substituting Eq.~\eqref{mfhmt} into Eq.~\eqref{dtb} yields
\begin{eqnarray}
{P(w_\text{S})\over \tilde{P}(-w_\text{S})}={Z_\text{S}(t_f)\over Z_\text{S}(t_i)}e^{\beta w_\text{S}}=e^{\beta( w_\text{S}-\Delta\mathcal{F}^\text{G}_\text{S})}\Rightarrow \langle e^{\beta( w_\text{S}-\Delta\mathcal{F}^\text{G}_\text{S})}\rangle=1,
\end{eqnarray}
which is the quantum fluctuation theorem for work in the strong-coupling regime~\cite{PhysRevLett.102.210401}.

\section{Quantum Thermodynamic Devices}\label{sec:sec4}

\subsection{Quantum thermometers}

Precise temperature measurement plays an increasingly vital role in quantum thermodynamics and
quantum technology. First, recent advances in quantum technology have extended the boundaries
of thermodynamics into new domains, where microscopic matter is cooled to ultralow
temperatures. Temperature is a primary thermodynamic quantity, and its measurement is
indispensable in quantum thermodynamics~\cite{Zhu_2020,Luo_2024}. Second, thermal fluctuations induced by finite
temperatures represent a major bottleneck in the practical implementation of quantum
technological tasks. Therefore, accurately sensing and controlling the temperature of quantum
matter is crucial for device fabrication and functional exploration in quantum technology.
However, precise temperature measurement at the quantum level often renders conventional
thermometry schemes ineffective. Consequently, the development of quantum thermometry
techniques has attracted significant attention in recent years. Although numerous quantum
thermometers exploiting different quantum effects have been proposed to enhance measurement
precision, accurately measuring low temperatures remains highly challenging. In existing
quantum thermometry schemes, the measurement error typically increases as the temperature
decreases. Reference~\cite{PhysRevApplied.17.034073} proposed a quantum thermometer in which the measurement error is
proportional to the temperature, thereby eliminating the problem of error divergence at low
temperatures observed in traditional quantum thermometers.

In quantum metrology, measuring a physical quantity $\theta$ involves several steps. First, a
quantum probe is prepared in a specific quantum state $\rho_\text{in}$. Second, the quantum probe is
coupled to the physical system under measurement, encoding the target physical quantity $\theta$
into the state of the quantum probe $\rho_\theta=\check{\mathcal E}\rho_\text{in}$. Here, the superoperator $\check{\mathcal E}$ acts on the Liouville
space of the density matrix and can represent either unitary or nonunitary dynamics. Third, a
physical observable $\hat{O}$ is selected to measure the quantum probe. Finally, the value and error
of $\theta$ are estimated from the measurement results. The error varies with different choices of
$\hat{O}$. According to quantum parameter estimation theory, optimizing over all possible observables $\hat{O}$
yields the ultimate error bound for $\theta$, known as the quantum Cram\'{e}r--Rao bound $\delta \theta=(\mathcal{N}\mathcal{F}_\theta)^{-1/2}$. In
this expression, $\mathcal{N}$ denotes the number of experimental trials, and $\mathcal{F}_\theta=\text{Tr}(\hat{L}_\theta^2\rho_\theta)$ represents the
quantum Fisher information. The symmetric logarithmic derivative $\hat{L}_\theta$ is determined by
$\partial_\theta\rho_\theta=(\hat{L}_\theta \rho_\theta+\rho_\theta\hat{L}_\theta)/2$~\cite{PhysRevLett.72.3439,Giovannetti2011,PhysRevLett.96.010401,Liu_2020}. The quantum Fisher information characterizes the maximum amount of information that
$\rho_\theta$ contains about $\theta$.

For Gaussian states of continuous-variable harmonic oscillators~\cite{Safranek2019}, the Wigner characteristic
function $\chi ({\pmb\gamma })\equiv\text{Tr}[\rho \hat{\mathcal D}({\gamma})]=\exp(-{\frac{1}{4}}{\pmb\gamma }^{\dag }{\pmb \sigma} {\pmb\gamma}-i{\mathbf{d}}^{\dag }K{\pmb\gamma })$ exhibits a quadratic form. Here, ${\pmb \gamma}=(\gamma,\gamma^*)^T$ and $K=\text{diag}(1,-1)$. The elements of the displacement
vector ${\mathbf{d}}$ and the covariance matrix ${\pmb \sigma}$ are given by $d_{i} =\text{Tr}(\rho \hat{A}_{i})$ and $\sigma _{ij} =\text{Tr}[\rho \{\Delta \hat{A}_{i},\Delta \hat{A}_{j}^{\dag}\}]$, respectively. Here, $\hat{\mathbf{A}}=(\hat{a},\hat{a}^\dag)^T$
and $\Delta \hat{A}_{i}=\hat{A}_{i}-d_{i}$. The quantum Fisher information for this state is
\begin{equation}
 \mathcal{F}_{\theta}=\frac{1}{2}[\text{vec}(\partial_\theta {\pmb \sigma})]^\dag\mathcal{M}^{-1}\text{vec}(\partial_\theta {\pmb \sigma})+2(\partial_{\theta}\mathbf{d})^{\dagger}\pmb{\sigma}^{-1}\partial_{\theta}\mathbf{d}, \label{Qfii}
\end{equation}
where $\mathcal{M}={\pmb\sigma}^*\otimes{\pmb\sigma}-K\otimes K$, and $\pmb{\sigma}^{*}$ denotes the complex conjugate of $\pmb{\sigma}$.

To measure the temperature of a reservoir in thermal equilibrium, a quantum harmonic oscillator
initially in a coherent state is selected as the quantum probe. Its Hamiltonian is given by
Eqs.~\eqref{tothm}--\eqref{hintc}, and its initial state is $ \rho_\text{tot}(0)=|\alpha_0\rangle\langle \alpha_0|\otimes {\exp(-\beta\hat{H}_\text{E})\over Z}$. The coupling between the oscillator probe and the
reservoir encodes the temperature in the probe state, with its dynamics governed by the master
equation~\eqref{eq:eq4}. The exact time-evolution solution for the harmonic oscillator quantum probe
starting from a coherent state is given by Eq.~\eqref{fnrt}. Substituting this solution into Eq.~\eqref{Qfii}
yields
\begin{equation}
\mathcal{F}_{T}(t)={M(t)[\partial_T v(t)]^2/v(t)}.\label{stdst}
\end{equation}
This quantum Fisher information can be attained by measuring the excitation number operator
$\hat{a}^\dag\hat{a}$ of the harmonic oscillator. Under the Born--Markov approximation, given $u_\text{MA}(t)=e^{-[\kappa+i(\omega_0+\Delta(\omega_0))]t}$ and $v_\text{MA}(t)=\bar{n}(\omega_0)(1-e^{-2\kappa t})$, we
obtain
\begin{equation}
\mathcal{F}_{T}^\text{MA}(t)=\bar{ F}_T(\omega_0){\bar{n}(\omega_0)+1\over \bar{n}(\omega_0)+(1-e^{-2\kappa t})^{-1} },\label{MAFI}
\end{equation}
where $\bar{ F}_T(\omega_0)\equiv(\beta \hbar\omega_0)^2 \bar{n}(\omega_0)[1+\bar{n}(\omega_0)]/T^2$ and $\bar{n}(\omega)=(e^{\beta \hbar \omega }-1)^{-1}$. It can be seen that $\mathcal{F}_{T}^\text{MA}(t)$ converges to $\bar{F}_T$ over time. This limit corresponds
precisely to the quantum Fisher information of the Gibbs thermal equilibrium state $\rho_\text{MA}(\infty)={\exp(-\beta\hat{H}_\text{S})\over Z_\text{S}}$.
Furthermore, in the high-temperature limit, $\lim_{T\rightarrow\infty}\bar{ F}_T(\omega_0)=T^{-2}$, which is known as the Landau bound. In the
low-temperature limit, $\lim_{T\rightarrow 0}\bar{ F}_T(\omega_0)=0$. This indicates that under the Born--Markov approximation, the
measurement error of this quantum thermometer diverges at low temperatures.

\begin{figure}[htbp]
    \centering
    \includegraphics[width=0.5\linewidth]{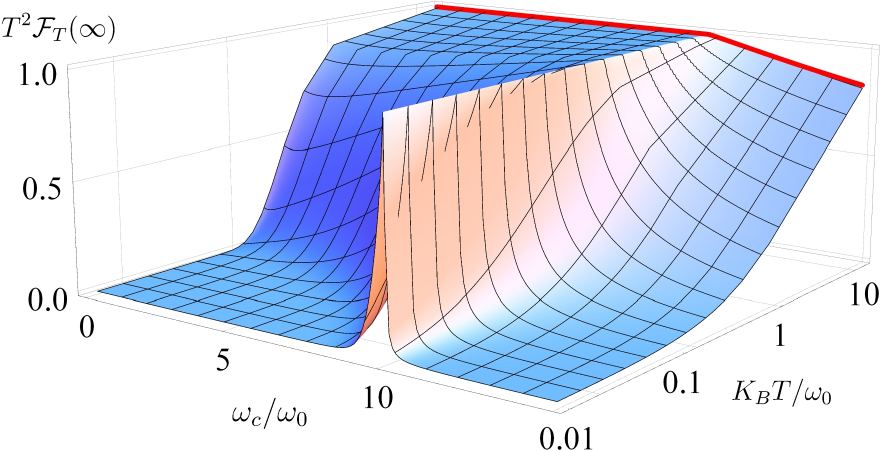}
    \caption{Quantum Fisher information for different temperatures and cutoff frequencies $\omega_c$.
        A bound state is formed at $\omega_c=10\omega_0$. The red solid line represents $[1-\mathcal{Z}^2M(\infty)]T^{-2}$. This figure is
        adapted from Ref.~\cite{PhysRevApplied.17.034073}.}
    \label{qtmt}
\end{figure}

As shown in Sec.~\ref{noneqther}, in the non-Markovian regime the nonequilibrium dynamics of a quantum
harmonic oscillator depend sensitively on the spectral characteristics of the composite system
formed with the thermal reservoir. When a bound state forms, the oscillator exhibits anomalous
quantum dissipation. Substituting Eqs.~\eqref{uu} and \eqref{vv} into Eq.~\eqref{stdst} yields
\begin{equation}
\mathcal{F}_T(\infty)\leq M(\infty){\int_0^\infty {\rm d}\omega \bar{{F}}_T(\omega)A_\omega(\infty)[1+\bar{n}(\omega)]},\label{stdqf}
\end{equation}
where $A_\omega(\infty)=\Theta(\omega)+{{\mathcal Z}^2J(\omega)/ (\omega-E_b)^2}$. First, $\int_0^\infty d\omega A_\omega(\infty)=1-\mathcal{Z}^2$ and $\lim_{T\rightarrow\infty}\bar{{F}}_T(\omega)=T^{-2}$ reduce Eq.~\eqref{stdqf} to $\lim_{T\rightarrow\infty}\mathcal{F}_T(\infty)\leq [1-\mathcal{Z}^2M(\infty)]T^{-2}$ in the high-temperature limit. This
result is consistent with the Landau bound~\eqref{MAFI} under the Born--Markov approximation. Second,
$v(\infty)$ and $A_{\omega}(\infty)$ exhibit infrared divergence at the critical point for bound-state formation.
Consequently, the integral in Eq.~\eqref{stdqf} is dominated by the infrared frequency range. Using $\lim_{\omega\rightarrow 0}\bar{{F}}_T(\omega)|_\text{CP}=T^{-2}$
at the critical point for bound-state formation, we transform Eq.~\eqref{stdqf} into
\begin{equation}\mathcal{F}_T(\infty)|_\text{CP}\leq T^{-2}.\label{marst}\end{equation}
This scaling relation holds for all temperatures.

Figure~\ref{qtmt} plots the quantum Fisher information for different temperatures and cutoff
frequencies $\omega_c$. In the high-temperature limit, the numerical results for the quantum Fisher
information approach $[1-\mathcal{Z}^2M(\infty)]T^{-2}$, as indicated by the red solid line. At the critical point for
bound-state formation, the scaling of the quantum Fisher information with temperature follows
the form of Eq.~\eqref{marst} across the entire temperature range. This demonstrates that the quantum
thermometer successfully overcomes the problem of diverging low-temperature errors in
conventional quantum thermometry by leveraging the criticality associated with bound-state
formation.

\begin{figure}[htbp]
    \centering
    \includegraphics[width=0.45\textwidth]{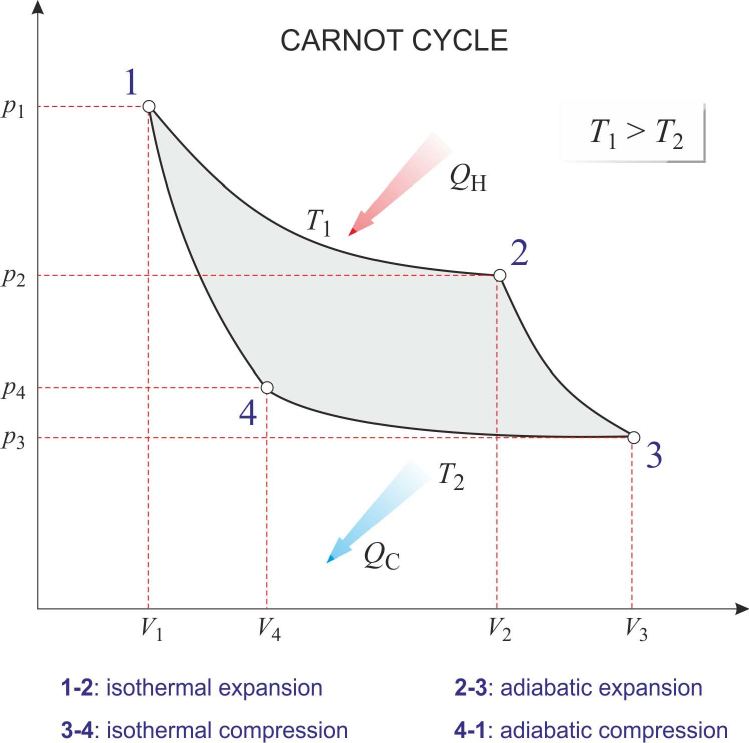}
    \caption{Representation of the four strokes of a Carnot cycle in the pressure--volume
        diagram, where $T_{1}=T_{\text{h}}$ and $T_{2}=T_{\text{c}}$.}
    \label{carnot}
\end{figure}

\subsection{Quantum heat engines}

A cycle of the classical Carnot heat engine comprises four strokes, as illustrated in Fig.~\ref{carnot}.
The efficiency of the classical Carnot heat engine is given by
\begin{equation}
    \eta_{C}=1-{T_\text{c}\over T_\text{h}}.
\end{equation}
By the second law of thermodynamics, the Carnot efficiency is the maximum heat-to-work
conversion efficiency achievable by classical heat engines. In recent years, designing schemes
that surpass the efficiency of conventional heat engines has garnered widespread attention~\cite{Zhuang_2026,Papadatos_2023,Liu_2023,Liu_2025,Li_2026}.

\begin{figure}[htbp]
    \centering
    \includegraphics[width=0.6\textwidth]{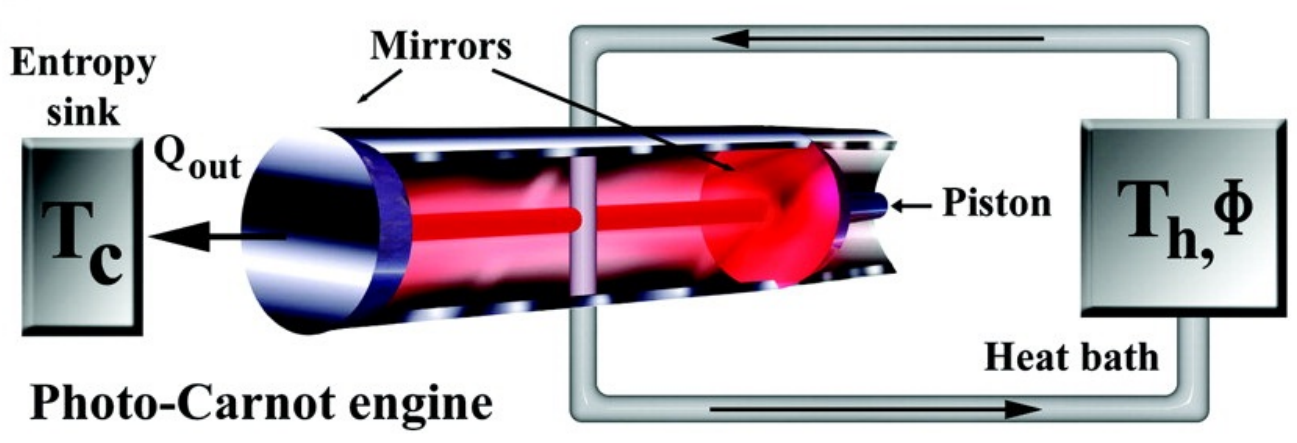}%
    \includegraphics[width=0.35\textwidth]{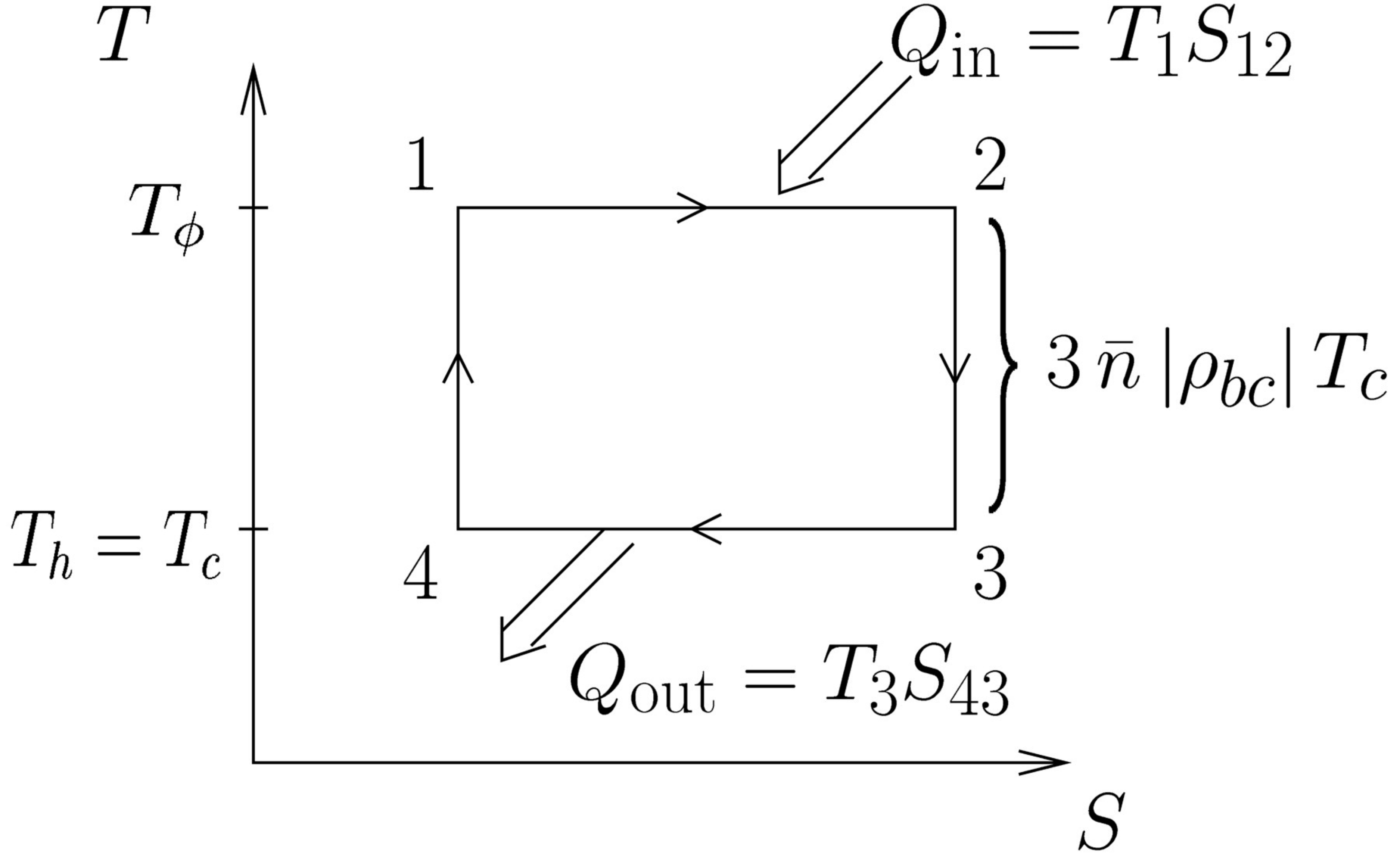}
    \caption{(Left) Schematic diagram of the photonic Carnot heat engine. (Right) Corresponding
        thermodynamic cycle in the temperature--entropy diagram. This figure is adapted from
        Ref.~\cite{doi:10.1126/science.1078955}.}
    \label{scler}
\end{figure}

Inspired by the micromaser and lasing without inversion, Scully \textit{et al.}~\cite{doi:10.1126/science.1078955} proposed a
photonic Carnot heat engine in 2003, as shown in Fig.~\ref{scler}. Its efficiency can exceed the Carnot
efficiency. The working substance of this heat engine consists of photons within a cavity. The
cavity features a movable wall that acts as a piston. Under radiation pressure, the photons
drive the piston. A stream of atoms acts as the hot reservoir for the photons. Each atom has
three levels, one excited state $|a\rangle$ and two nearly degenerate ground states $|b\rangle$ and $|c\rangle$. The
cycle consists of four strokes.

\begin{enumerate}
    \item \emph{Isothermal expansion $1\rightarrow 2$.} Atoms pass through the cavity in succession. Their
        thermally excited state at the high temperature $T_\text{h}$ is $\rho=\sum_{j=a,b,c}P_{j}|j\rangle\langle j|+(\rho_{bc}|b\rangle\langle c|+\text{h.c.})$. This process brings the
        cavity photons to thermal equilibrium, with the corresponding average photon number
        given by
\begin{equation}
      \bar{n}_\phi=\bar{n}(1-\bar{n}\varepsilon\cos\phi),
  \end{equation}
where $\bar{n}=({P_b+P_c\over 2P_a}-1)^{-1}$, $\rho_{bc}=|\rho_{bc}|\cos\phi$, and $\varepsilon={2|\rho_{bc}|\over P_b+P_c}$. Using $\bar{n}=(e^{\hbar\Omega_1/k_BT_\text{h}}-1)^{-1}\simeq k_BT_h/\hbar\Omega$, where $\Omega_1$ denotes the photon frequency, one can express
the photon temperature as
\begin{equation}
      T_\phi=T_\text{h}(1-\bar{n}\varepsilon \cos\phi).
  \end{equation}
    \item \emph{Adiabatic expansion $2\rightarrow 3$.} The atomic beam is turned off, and the frequency of
        the cavity photons changes from $\Omega_1$ to $\Omega_2$.
    \item \emph{Isothermal compression $3\rightarrow 4$.} The system undergoes isothermal compression at
        $T_\text{c}$ in contact with the entropy reservoir.
    \item \emph{Adiabatic compression $4\rightarrow 1$.} The cavity field frequency returns from $\Omega_2$ to
        $\Omega_1$.
\end{enumerate}

The efficiency of the photonic heat engine is defined as $\eta_\phi=(Q_\text{in}-Q_\text{out})/Q_\text{in}=(T_\phi S_{12}+T_\text{c}S_{43})/T_\phi S_{12}$. In the high-temperature limit
$k_BT\gg \hbar\Omega$ and the limit of small expansion $\Omega_1-\Omega_2\ll \Omega$, $S_{12}=S_{43}=k_B(\Omega_1-\Omega_2)/\Omega$. This yields
\begin{equation}
    \eta_\phi\simeq 1-{T_\text{c}\over T_\text{h}}
    -{T_\text{c}\over T_\text{h}}\bar{n}\varepsilon\cos\phi
    =\eta_C-{T_\text{c}\over T_\text{h}}\bar{n}\varepsilon\cos\phi,
\end{equation}
from which it follows that when $\phi=\pi$, $\eta_\pi$ reaches its maximum and can exceed the Carnot efficiency
$\eta_{C}$. Since $\phi$ represents the phase of the off-diagonal elements of the density matrix, a
nonzero value indicates the presence of quantum coherence. This result implies that quantum
coherence can serve as a resource for enhancing heat engine efficiency.

\begin{figure}[htbp]
    \centering
    \includegraphics[width=0.5\linewidth]{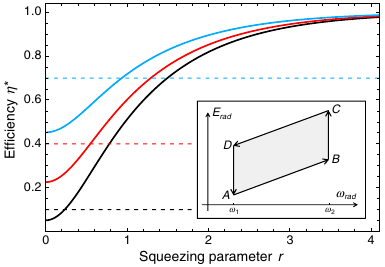}
    \caption{Optimal efficiency of the quantum Otto heat engine as a function of the reservoir
        squeezing parameter $r$. The dashed line represents the corresponding Carnot
        efficiency. The curves from top to bottom correspond to $\beta_2/\beta_1=0.9$, $0.6$, and $0.3$,
        respectively. This figure is adapted from Ref.~\cite{PhysRevLett.112.030602}.}
    \label{OTTO}
\end{figure}

Reference~\cite{PhysRevLett.112.030602} proposes a quantum Otto heat engine using a quantum harmonic oscillator as the
working substance. By exploiting quantum squeezing, this engine can also surpass the Carnot
efficiency. The cycle consists of four strokes.

\begin{enumerate}
    \item \emph{Isentropic compression $A\rightarrow B$.} At the starting point $A$ of the cycle, the
        harmonic oscillator is in a thermal equilibrium state with frequency $\omega_1$ and inverse
        temperature $\beta_1$. Its average energy is
\begin{equation}
      \langle \hat{H}\rangle_A={\hbar\omega_1\over 2}\coth\Big({\beta_1\hbar\omega_1\over 2}\Big).
  \end{equation}
As the oscillator evolves unitarily from point $A$ to point $B$, its frequency increases to
$\omega_2$ while its entropy remains constant. The average energy at point $B$ is
\begin{equation}
      \langle \hat{H}\rangle _B={\hbar\omega_2\over 2}Q_1^*\coth\Big({\beta_1\hbar\omega_1\over 2}\Big),
  \end{equation}
where $Q_1^*$ is termed the adiabaticity factor~\cite{10.1143/ptp/9.4.381,PhysRevE.77.021128,DEFFNER2010200}. It quantifies nonadiabatic effects during the
change in frequency from $\omega_{1}$ to $\omega_{2}$. In the adiabatic regime, $Q_1^*=1$, whereas in the
nonadiabatic regime, $Q_1^*\neq1$. For a specified frequency driving protocol $\omega(t)$, the explicit
expression for $Q_1^*$ is available in Refs.~\cite{PhysRevE.77.021128,DEFFNER2010200}.
    \item \emph{High-temperature thermalization $B\rightarrow C$.} The harmonic oscillator couples to a
        high-temperature squeezed thermal reservoir characterized by an inverse temperature
        $\beta_2<\beta_1$ and a squeezing parameter $r$. Upon reaching equilibrium, the oscillator resides
        in a squeezed thermal state. Its mean phonon number is given by $\langle \hat{n}(\beta_2,r)\rangle=\langle \hat{n}\rangle +(2\langle \hat{n}\rangle +1)\sinh^2r$, where $\langle \hat{n}\rangle=[\exp(\hbar\omega_2\beta_2)-1]^{-1}$. The
        mean energy at point $C$ is
\begin{equation}
      \langle \hat{H}\rangle_C=\hbar\omega_2\langle n(\beta_2,r) \rangle={\hbar\omega_2\over 2}\coth\Big({\beta_2\hbar\omega_2\over 2}\Big)\Delta H(r),
  \end{equation}
where $\Delta H(r)=1+(2+1/\langle \hat{n}\rangle)\sinh^2 r$.
    \item \emph{Isentropic expansion $C\rightarrow D$.} The oscillator frequency decreases from $\Omega_2$ to
        $\Omega_1$ via unitary evolution. The average energy at point $D$ is
\begin{equation}
     \langle \hat{H}\rangle _D={\hbar\omega_1\over 2}Q_2^*\coth\Big({\beta_2\hbar\omega_2\over 2}\Big)\Delta H(r),
  \end{equation}
where $Q_{2}^{*}$ denotes the adiabaticity factor for this process.
    \item \emph{Low-temperature cooling $D\rightarrow A$.} The harmonic oscillator comes into contact with
        a heat reservoir at inverse temperature $\beta_1$ and reaches equilibrium. It thus returns
        to the thermal equilibrium state at point $A$, characterized by frequency $\omega_1$ and
        inverse temperature $\beta_1$.
\end{enumerate}

The total work performed by the harmonic oscillator is $W=\langle \hat{H}\rangle_B-\langle \hat{H}\rangle_A+\langle \hat{H}\rangle_D-\langle \hat{H}\rangle_C$, and the total heat absorbed is
$Q=\langle \hat{H}\rangle_B-\langle \hat{H}\rangle _C$. The heat engine efficiency is defined as the total work divided by the absorbed heat,
\begin{equation}
    \eta=1-{\omega_1\over\omega_2}{\coth\Big({\beta_1\hbar\omega_1\over 2}\Big)-Q_2^*\coth\Big({\beta_2\hbar\omega_2\over 2}\Big)\Delta H(r)\over Q_1^*\coth\Big({\beta_1\hbar\omega_1\over 2}\Big)-\coth\Big({\beta_2\hbar\omega_2\over 2}\Big)\Delta H(r) }.
\end{equation}
Considering adiabatic evolution $Q_{1/2}^*=1$ and the high-temperature limit $\hbar\beta_i\omega_i\ll 1$, one finds that the heat
engine efficiency reaches its maximum when $\omega_2/\omega_1=\sqrt{\beta_1(1+2\sinh^2 r)/\beta_2}$. The maximum efficiency is
\begin{equation}
    \eta^*=1-\sqrt{\beta_2\over\beta_1(1+2\sinh^2r)},
\end{equation}
which, for $r=0$, reduces to $\eta_\text{CA}=1-\sqrt{\beta_2/\beta_1}$, precisely the expression for the Curzon--Ahlborn efficiency.
It is important to emphasize that the Curzon--Ahlborn efficiency refers to the heat-to-work
conversion efficiency of a finite-time heat engine at maximum power output. Its physical
meaning therefore differs somewhat from that of $\eta^{*}$ in the preceding equation.

Figure~\ref{OTTO} illustrates the variation of the optimal efficiency $\eta^*$ of the quantum Otto heat
engine and the corresponding Carnot efficiency with the squeezing parameter $r$ of the hot
reservoir. The results indicate that $\eta^*$ can exceed the corresponding Carnot efficiency within
a finite range of squeezing. Although this outcome appears to violate the second law of
thermodynamics, the traditional definition of Carnot efficiency presupposes that both the high-
and low-temperature reservoirs exchanging heat with the working substance are in thermal
equilibrium, thereby possessing well-defined temperatures. If a reservoir is in a
nonequilibrium steady state, its temperature lacks a rigorous definition in principle.
Consequently, one cannot define the Carnot efficiency for a thermodynamic cycle involving
nonequilibrium reservoirs. Applying the traditional definition in this case can yield
efficiencies that exceed the Carnot limit, seemingly contradicting the second law of
thermodynamics. Similar ``anomalous'' phenomena have been reported in the literature~\cite{PhysRevLett.112.030602,PhysRevE.86.051105,Abah_2014}. To
address this issue, a viable solution involves defining an effective temperature based on the
statistical characteristics of nonequilibrium reservoirs, thereby establishing a generalized
Carnot efficiency. Reference~\cite{PhysRevLett.112.030602} demonstrates that although the optimal efficiency of the heat
engine can surpass the traditional Carnot efficiency, it remains below the generalized Carnot
efficiency. This finding confirms the restoration of the second law of thermodynamics.

Furthermore, quantum squeezing constitutes a valuable quantum resource. Its preparation and
maintenance require substantial external energy input. Therefore, this energy cost should in
principle be included in efficiency calculations. However, Ref.~\cite{PhysRevLett.112.030602} does not account for this
effect. In the thermal cycle designed in that study, the high-temperature heat reservoir is
assumed to be in a squeezed thermal state. The preparation process is assumed to be complete
and the squeezed thermal state stationary. Consequently, the energy cost required to maintain
quantum squeezing is ignored. How the results change when the energy costs for preparing and
maintaining quantum squeezing are included remains a significant physical problem that has not
been fully resolved.

\subsection{Quantum refrigerators}

In addition to the quantum heat engines described earlier, quantum refrigerators represent
another important class of quantum thermodynamic devices. Quantum absorption refrigeration is a
typical cooling scheme within this category. Like conventional absorption refrigeration, it
uses temperature gradients across multiple heat reservoirs to achieve cooling without external
work input. This approach provides another important model system for studying thermodynamic
cycles at the microscopic scale~\cite{PhysRevLett.2.262,PhysRevLett.108.070604}. The concept of the quantum absorption refrigerator traces
back to the work of Scovil and Schulz-DuBois, who studied three-level masers as heat
engines~\cite{PhysRevLett.2.262}. Subsequently, Geusic \textit{et al.}~\cite{Correa2014} established an equivalent model for the
quantum Carnot cycle using a three-level system. Linden, Popescu, and Skrzypczyk~\cite{PhysRevLett.105.130401} proposed
several designs for self-contained few-body refrigerators. These foundational studies have
stimulated extensive research on the fundamental principles~\cite{PhysRevE.92.012136,Maslennikov2019,PhysRevLett.2.262} and technical applications~\cite{PhysRevB.94.235420,Du_2018,PhysRevLett.132.210403}
of quantum absorption refrigerators.

The most basic model of a quantum absorption refrigerator is a three-level system. The three
energy levels are denoted as $|0\rangle$, $|1\rangle$, and $|2\rangle$, with corresponding energies $0=E_0<E_1<E_2$. The transition frequencies
are defined as $\omega_c\equiv (E_1-E_0)/\hbar$, $\omega_w\equiv  (E_2-E_1)/\hbar$, and $\omega_h\equiv (E_2-E_0)/\hbar$. These frequencies satisfy the energy
conservation condition $\omega_h=\omega_c+\omega_w$. The Hamiltonian is expressed as
\begin{equation}
\hat{H}_{\text{S}}= \hbar\omega_c|1\rangle\langle1|+\hbar\omega_h|2\rangle\langle2|.
\end{equation}
To realize the refrigeration cycle, this three-level system must couple to three bosonic
thermal reservoirs at distinct temperatures. The work reservoir (w) couples to the pair of
levels $|1\rangle,|2\rangle$, the hot reservoir (h) couples to $|0\rangle,|2\rangle$, and the cold reservoir (c) couples to $|0\rangle,|1\rangle$~\cite{PhysRevLett.2.262}. The
temperatures of these three reservoirs satisfy $T_w>T_h>T_c$. Under the Born--Markov approximation, the
reduced dynamics of the system are described by the quantum master equation
\begin{equation}
\dot{\rho}=-\frac{i}{\hbar}[\hat{H}_{\text{S}},\rho]+\sum_{\alpha=c,h,w}\hat{\mathcal{L}}_\alpha[\rho],
\end{equation}
where $\hat{\mathcal{L}}_\alpha[\rho] = \gamma_\alpha (1+\bar{n}_\alpha) (2\hat{L}_\alpha \rho \hat{L}_\alpha^\dagger-\hat{L}_\alpha^\dagger \hat{L}_\alpha \rho - \rho \hat{L}_\alpha^\dagger \hat{L}_\alpha ) + \gamma_\alpha \bar{n}_\alpha (2\hat{L}_\alpha^\dagger \rho \hat{L}_\alpha-\hat{L}_\alpha \hat{L}_\alpha^\dagger \rho - \rho \hat{L}_\alpha \hat{L}_\alpha^\dagger ) $ represents the Lindblad dissipator for reservoir $\alpha$, $\gamma_\alpha$ denotes the dissipation
rate, and $\bar{n}_\alpha\equiv [e^{ \hbar\omega_\alpha / (k_B T_\alpha)}-1]^{-1}$ is the average number of thermal photons at the resonant frequency. The jump
operators for the three reservoirs are $\hat{L}_c=|0 \rangle \langle  1|,~\hat{L}_w=|1 \rangle \langle 2|,~\hat{L}_h=|0 \rangle \langle 2|$. Consequently, the average heat current from each
reservoir into the system is defined as $J_\alpha\equiv\mathrm{Tr}\{\hat{H}_{\text{S}}\hat{\mathcal{L}}_\alpha[\rho]\}$. Here, $J_c>0$ indicates that the system continuously
extracts heat from the cold reservoir to achieve refrigeration, with the cooling power given by
$J_c$.

The operating principle of this three-level refrigerator can be intuitively understood through
the concept of virtual temperature~\cite{PhysRevLett.2.262,PhysRevLett.105.130401}. First, let the coupling strength between the cold
reservoir and the system approach zero, i.e., $\gamma_c\to0$. In this scenario, the system exchanges
energy only with the work and hot reservoirs. Let the occupation probabilities of the three
system energy levels be $p_0,p_1,p_2$. In the weak-coupling limit, each reservoir reaches equilibrium
with its respective resonant transition levels, satisfying the local detailed balance condition
$p_2/p_0 = e^{-(\hbar\omega_h)/(k_B T_h)},p_2/p_1 = e^{-(\hbar\omega_w)/(k_B T_w)}$. Eliminating $p_2$ immediately yields the population ratio between levels $|0\rangle$ and
$|1\rangle$ as $p_1/p_0 = e^{-[(\hbar\omega_h)/(k_B T_h)-(\hbar\omega_w)/(k_B T_w)]}$. For an effective two-level system with frequency $\omega_c$, this is equivalent to the
thermal equilibrium population ratio $ e^{-(\hbar\omega_c)/(k_B T_v)}$, with the temperature given by
\begin{equation}
    T_v     = \frac{\omega_h-\omega_w}{\omega_h/T_h - \omega_w/T_w},
\end{equation}
which is called the virtual temperature of levels $|0\rangle$ and $|1\rangle$. The coupling
between the system and the cold reservoir is then switched on. Based on the preceding analysis, this configuration
is equivalent to coupling an effective two-level system at temperature $T_v$ with a cold
reservoir at temperature $T_c$. When the system parameters are such that $T_v<T_c$, a nonequilibrium
heat current flows from the cold reservoir to the system. The net effect of the entire cycle is
that heat is pumped from the low-temperature cold reservoir to the high-temperature hot
reservoir, thereby achieving active refrigeration of the cold reservoir. The condition $T_v=T_c$
corresponds to the reversible point, where the entire system reaches global thermodynamic
equilibrium and the cooling power is strictly zero.

The coefficient of performance for refrigeration is defined as the ratio of heat extracted from
the cold reservoir to the heat input from the work reservoir, expressed as $\epsilon\equiv J_c/J_w$. When the
system reaches a steady state, the population of each energy level remains constant. This
implies that the net particle fluxes through the cold reservoir transitions and the work
reservoir transitions are equal, satisfying $J_c/ (\hbar\omega_c)=J_w/ (\hbar\omega_w)$. Consequently, $\epsilon=\omega_c/\omega_w$. The theoretical
upper limit of this coefficient of performance is given by the Carnot limit~\cite{PhysRevLett.108.070604}
\begin{equation}
\epsilon \le \epsilon_{\mathrm{C}} = \frac{T_c(T_w-T_h)}{T_w(T_h-T_c)},
\end{equation}
where $\epsilon_{\mathrm{C}}$ denotes the Carnot coefficient of performance. This limit is attainable only under
reversible conditions where the cooling power approaches zero. Under practical operating
conditions with finite power, the coefficient of performance is subject to stricter
constraints. Correa \textit{et al.}~\cite{PhysRevE.87.042131,Correa2014} demonstrated that for a broad class of quantum
absorption refrigerators, the coefficient of performance at maximum cooling power satisfies the
universal bound $\epsilon_* \le \frac{d_c}{d_c+1} \epsilon_{\mathrm{C}}$, where $d_c$ represents the geometric spatial dimension of the cold
reservoir. This result reveals a strict gap between the coefficient of performance under finite
power and the Carnot limit, determined by the spatial dimension of the reservoir.

Beyond the three-level model, the theoretical framework of quantum absorption refrigerators has
evolved toward greater complexity and scalability. Diverse design schemes have emerged,
including those based on two qubits, four quantum dots, noise-assisted mechanisms, and
Josephson circuits~\cite{PhysRevE.92.012136,PhysRevLett.110.256801,PhysRevLett.108.070604,Chen_2012,PhysRevApplied.16.044061}. Quantum absorption refrigerators have been demonstrated in trapped-ion
systems~\cite{Maslennikov2019}, superconducting circuit platforms~\cite{Sundelin2026}, and nuclear magnetic resonance systems~\cite{PhysRevLett.132.210403}.
Furthermore, Nie \textit{et al.}~\cite{PhysRevLett.129.100603} experimentally demonstrated that cooling can be achieved
using an indefinite causal order of two thermalization channels, even when the system and
thermal reservoir are at the same temperature. These experiments not only verify core concepts
such as virtual temperature and noise-assisted transport but also provide a technical
foundation for integrating quantum refrigerators into quantum processors or sensors in the
future.

\subsection{Quantum batteries}

The continuous growth in energy demand and increasing concern over environmental issues have
stimulated research into transformative energy storage and supply devices. Traditional
batteries primarily rely on electrochemical principles. In recent decades, miniaturized
batteries have driven the development of successive generations of electronic devices, while
the rapid development of new energy vehicles has imposed new requirements on high-power
batteries. Although developing advanced materials to optimize existing device performance
offers immediate solutions, designing new device architectures based on different physical
principles represents a long-term strategy. Researchers anticipate that combining quantum
properties of microscopic systems, such as entanglement, with bottom-up atom-by-atom
fabrication will yield a new class of energy storage and supply devices known as quantum
batteries~\cite{RevModPhys.96.031001,Wang_2026,Wen_2025,Li_2026_010303}. These devices promise smaller sizes, higher charging power, greater capacity,
and more extractable work. Early research suggests that these devices have considerable
potential to facilitate a transition to new energy sources and help meet future energy demands.
Whereas traditional batteries rely on electrochemical reactions, quantum batteries store energy
in the quantized energy levels of microscopic systems. As safe, sustainable, and pollution-free
energy storage and supply devices, they could become a next-generation alternative to the
batteries widely used today.

The operation of a quantum battery involves charging, storage, and discharging. Charging can be
achieved either by supplying energy from a classical field or by coherently coupling the
quantum battery with another quantum system acting as a charger to transfer energy. Charging
power, defined as the energy stored per unit charging time, is a critical metric for evaluating
quantum battery performance. Studies indicate that for a quantum battery composed of $N$
two-level atoms, the charging power scales with $N$ as $P\propto N^{3/2}$ due to quantum entanglement. In
contrast, the power of current batteries scales linearly with the number of battery cells. This
suggests that the charging power of quantum batteries is $\sqrt{N}$ times that of current
batteries~\cite{PhysRevLett.120.117702}.

For the Dicke quantum battery reported in Ref.~\cite{PhysRevLett.120.117702}, the charging power scales as $P \propto N^{3/2}$. The
physical origin of the associated enhancement by a factor of $\sqrt{N}$ has been extensively
discussed. Subsequent studies~\cite{PhysRevB.99.205437,PhysRevResearch.2.023113} suggest that this scaling relationship arises from collective
effects generated by effective long-range interactions mediated by a common cavity mode, rather
than from quantum entanglement or quantum coherence in the strict sense. Xu and Li~\cite{xu2024commenthighpowercollectivecharging} further
pointed out that this enhancement depends on the assumption that the coupling strength $\bar{\lambda}$
does not vary with $N$. This assumption is equivalent to increasing the density of two-level
systems while keeping the cavity mode volume fixed. If the density of two-level systems is
fixed, implying $\bar{\lambda} \propto 1/\sqrt{N}$, the enhancement disappears. Ferraro \textit{et al.}~\cite{ferraro2024replycommenthighpowercollective} acknowledged this
analysis in their response. They emphasized that although the scaling improvement in charging
power does not originate from quantum entanglement, it remains a result of collective effects.
Since increasing the number of atoms while fixing the cavity volume is feasible in many
experimental scenarios, this collective enhancement retains practical significance. This
discussion has also prompted subsequent work to seek quantum battery schemes with genuine
quantum advantages~\cite{PhysRevLett.125.236402,PhysRevResearch.7.013151}.

\begin{figure}[htbp]
    \centering
    \includegraphics[width=0.65\linewidth]{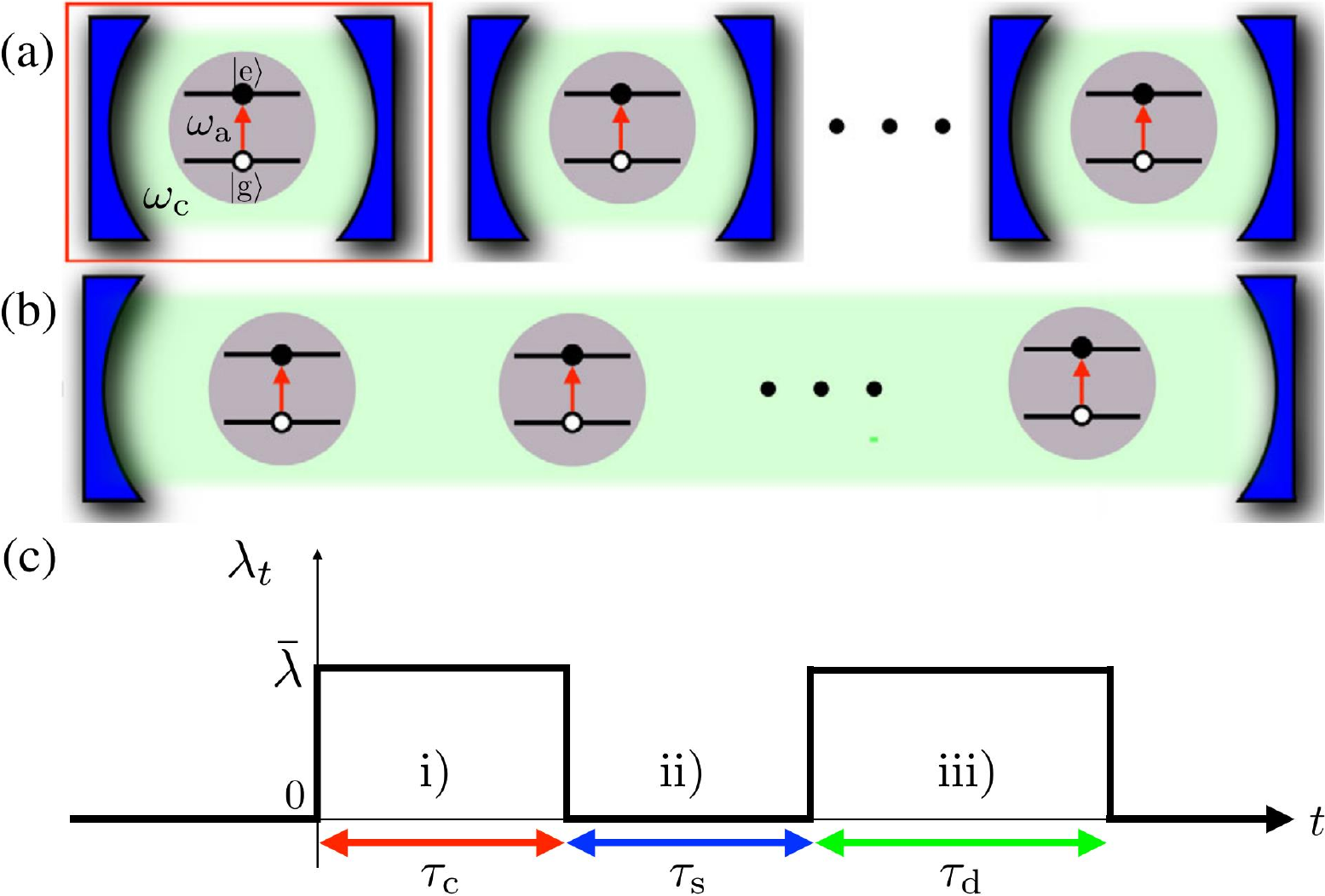}
    \caption{(a) Schematic diagram of the parallel charging protocol. (b) Schematic diagram of
        the collective charging protocol. (c) Charging, storage, and discharging processes.
        This figure is adapted from Ref.~\cite{PhysRevLett.120.117702}.}
    \label{QB1}
\end{figure}

In the absence of environmental influences, a quantum system with a discrete energy spectrum
can achieve long-term energy storage. Multiple such systems can constitute a many-body quantum
battery. Its charging efficiency depends on the charging protocol, which can be parallel or
collective. In the parallel charging scheme shown in Fig.~\ref{QB1}(a), each system couples to an
independent cavity that acts as its charger. The individual quantum batteries are charged in
parallel. In the collective charging scheme shown in Fig.~\ref{QB1}(b), multiple systems couple to
the same cavity, which acts as a common charger for the many-body quantum battery. For
two-level systems, the composite-system Hamiltonian for both charging schemes can be expressed
as
\begin{equation}
    \hat{H}_{\lambda_t}^{(N)}=\hbar\omega_c\hat{a}^\dagger\hat{a}+\hbar\omega_a\hat{J}_z+2\hbar\omega_c\lambda_t\hat{J}_x(\hat{a}^\dagger+\hat{a}),\label{HN}
\end{equation}
where $\hat{a}^\dagger$ ($\hat{a}$) denotes the creation (annihilation) operator for cavity photons with
frequency $\omega_c$. The operator $\hat{J}_\alpha=\frac{1}{2}\sum_i^N\hat{\sigma}_i^\alpha$ ($\alpha=x,y,z$) represents the collective spin operator for $N$
two-level systems with transition frequency $\omega_a$. The parameter $\lambda_t$ is a dimensionless
quantity characterizing the coupling strength between the two-level systems and the cavity. As
shown in Fig.~\ref{QB1}(c), during the charging interval $0<t<\tau_c$, the coupling is $\lambda_t=\bar{\lambda}$. During the
storage interval $\tau_c<t<\tau_c+\tau_s$, it is $\lambda_t=0$. Finally, during the discharging interval $\tau_c+\tau_s<t<\tau_c+\tau_s+\tau_d$, it is $\lambda_t=\bar{\lambda}$.
It is assumed that all two-level systems are initially in the ground state and the cavity is in the
Fock state $\vert N\rangle$.

\begin{figure}[htbp]
    \centering
    \includegraphics[width=0.8\linewidth]{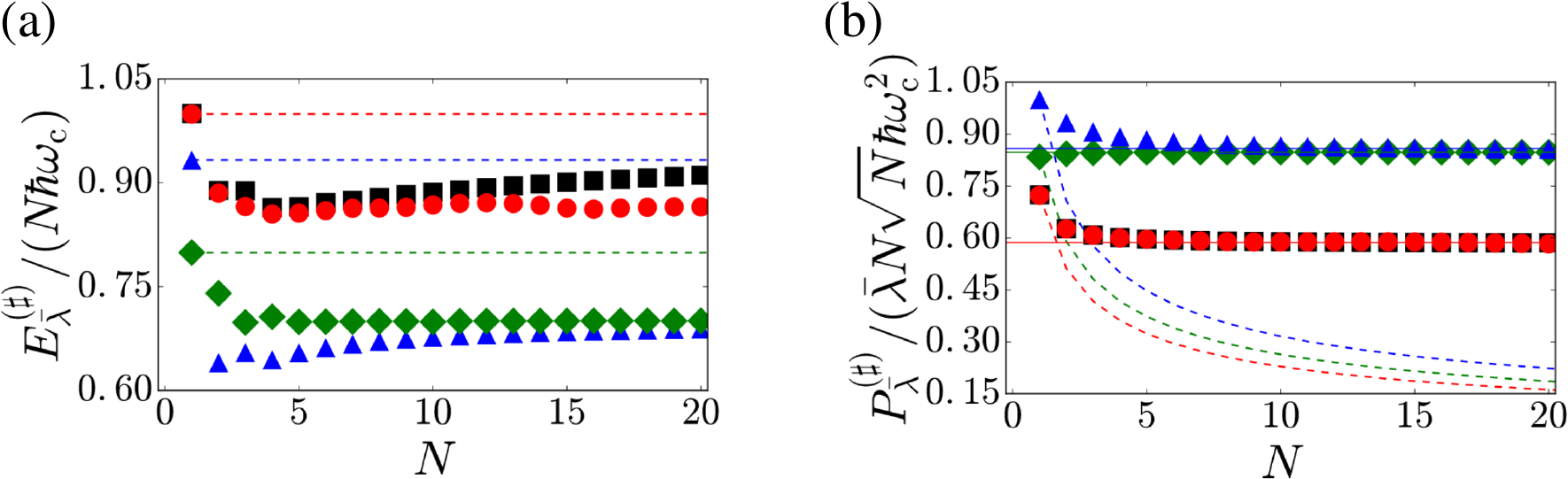}
    \caption{(a) Maximum stored energy $E_{\bar{\lambda}}^{(\#)}$ as a function of the number $N$ of quantum
        batteries. (b) Maximum average charging power $P_{\bar{\lambda}}^{(\#)}$ as a function of the number $N$ of
        quantum batteries. The black squares show the results of the Tavis--Cummings model for
        $\bar{\lambda}$ equal to $0.05$. The red circles, blue triangles, and green diamonds show the
        results of the Dicke model for $\bar{\lambda}$ equal to $0.05,0.5,2.0$, respectively. The red, blue, and
        green dashed lines show the results of the Rabi model for $\bar{\lambda}$ equal to $0.05,0.5,2.0$,
        respectively. This figure is adapted from Ref.~\cite{PhysRevLett.120.117702}.}
    \label{QB2}
\end{figure}

For $N=1$, Eq.~(\ref{HN}) corresponds to the parallel charging scheme of the Rabi battery. The stored
energy and average charging power are given by
\begin{equation}
    E_{\bar{\lambda}}^{(\parallel)}(\tau_c)=\hbar\omega_cN\mathcal{F}_E(\bar{\lambda})\propto N,
\end{equation}
\begin{equation}
    P_{\bar{\lambda}}^{(\parallel)}(\tau_c)=\hbar\omega_c^2N\mathcal{F}_P(\bar{\lambda})\propto N,
\end{equation}
where $\mathcal{F}_E(\bar{\lambda})$ and $\mathcal{F}_P(\bar{\lambda})$ are dimensionless functions of $\bar{\lambda}$. Consequently, the Rabi battery offers
no advantage in charging power compared to conventional batteries. When $N\neq1$, Eq.~(\ref{HN})
corresponds to the collective charging protocol for the Dicke battery, where the stored energy
and average charging power are given by
\begin{equation}
    E_{\bar{\lambda}}^{(\#)}(\tau_c)= \hbar \omega_c[\langle\Psi_{\bar{\lambda}}^{(N)}(\tau_c)\vert\hat{J}_z\vert\Psi_{\bar{\lambda}}^{(N)}(\tau_c)\rangle-\langle\Psi_{\bar{\lambda}}^{(N)}(0)\vert\hat{J}_z\vert\Psi_{\bar{\lambda}}^{(N)}(0)\rangle],
\end{equation}
\begin{equation}
    P_{\bar{\lambda}}^{(\#)}(\tau_c)=\frac{E_{\bar{\lambda}}^{(\#)}(\tau_c)}{\tau_c}.
\end{equation}
As shown in Fig.~\ref{QB2}, the maximum stored energy in the collective charging scheme, when scaled
by a factor of $N^{-1}$, rapidly converges to an asymptotic value as $N$ increases. This indicates
that $E_{\bar{\lambda}}^{(\#)}\propto N$. Similarly, the maximum average charging power, when scaled by a factor of $N^{-3/2}$, also
rapidly converges to an asymptotic value with increasing $N$, demonstrating that $P_{\bar{\lambda}}^{(\#)}\propto N^{3/2}$.
Consequently, the Dicke battery exhibits a quantum advantage of $\sqrt{N}$ in charging power compared
to conventional batteries. This quantum advantage arises from the collective effects of
multiple two-level systems mediated by cavity photons.

\begin{figure}[htbp]
    \centering
    \includegraphics[width=0.5\textwidth]{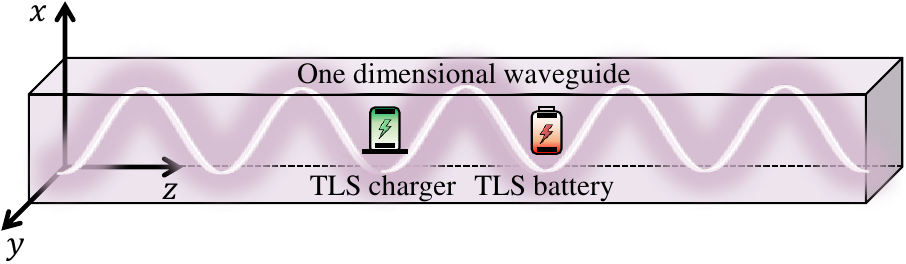}\\
    \includegraphics[width=0.5\textwidth]{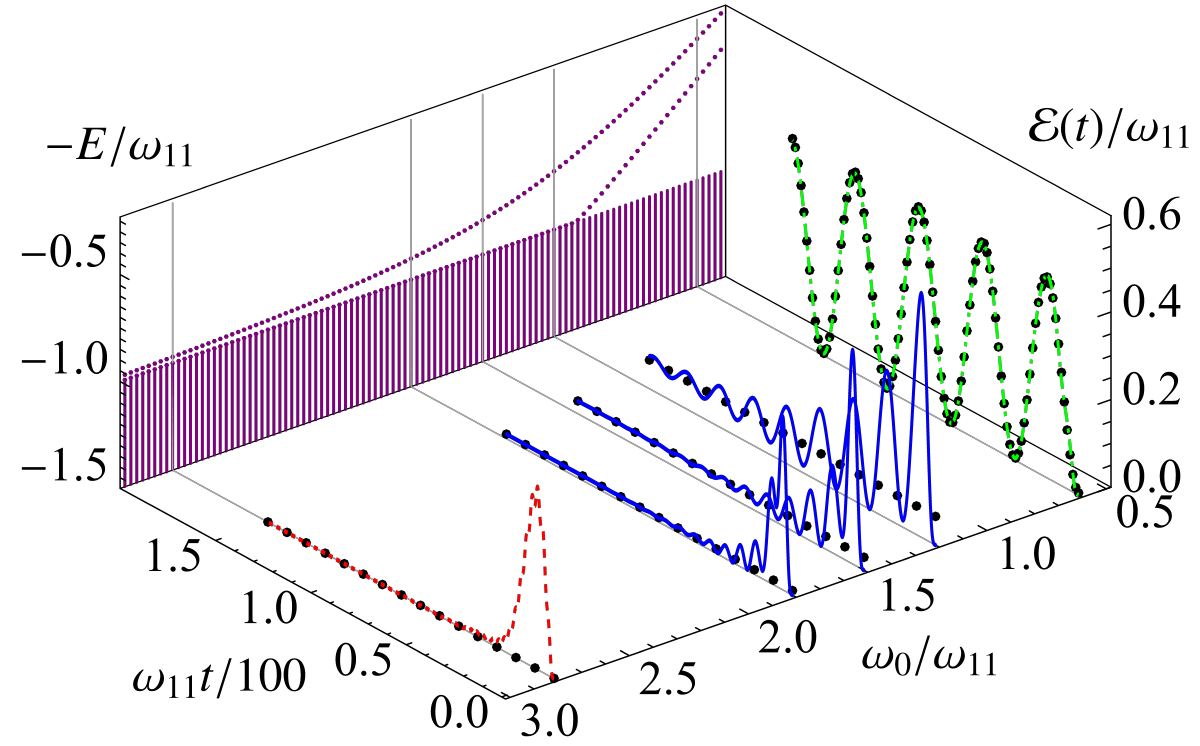}
    \caption{(Top) Schematic diagram of the remote charging scheme for a quantum battery.
        (Bottom) Correspondence between the charging dynamics of the quantum battery and the
        energy spectrum of the composite system. The purple dotted line represents the energy
        spectrum of the system. The green dash-dotted line, blue solid line, and red dashed
        line show the simulated charging dynamics of the quantum battery for different numbers
        of bound states. This figure is adapted from Ref.~\cite{PhysRevLett.132.090401}.}
    \label{QB4}
\end{figure}

However, the inherent fragility of quantum systems presents two major challenges to the
realization of quantum batteries. On the one hand, quantum batteries inevitably couple to the
external environment, leading to the loss of quantum coherence, known as decoherence. This
process causes spontaneous discharge, or aging, of the quantum battery. On the other hand,
during the charging process, the coupling strength between microscopic systems decays rapidly
with increasing distance. Consequently, the quantum battery and charger must be very close to
each other for effective energy transfer. Furthermore, this charging method, which relies on
coherent coupling between the quantum battery and the charger, is inevitably susceptible to
failure due to decoherence. Therefore, a key scientific issue in this field is to seek more
robust quantum states amenable to integration, more stable quantum control methods, and new
device schemes with enhanced resistance to decoherence to support the required architecture for
quantum batteries.

Reference~\cite{PhysRevLett.132.090401} proposed a quantum battery scheme in which a common one-dimensional waveguide
environment enables long-distance charging and suppresses decoherence. As shown in Fig.~\ref{QB4},
two two-level systems are placed in a rectangular metal waveguide. One serves as the charger
and the other as the quantum battery. The distance between the charger and the quantum battery
is much greater than the range of their dipole--dipole interaction, preventing direct energy
transfer between them. The electromagnetic field in the waveguide acts as a common environment
for both the charger and the quantum battery, coupling with them to form a composite system.
The energy spectrum of the composite system in Fig.~\ref{QB4} shows that isolated energy levels,
known as bound states, form outside the continuous energy band. These bound states lead to
distinctly different charging outcomes. In the absence of bound states, the energy of the
quantum battery rapidly dissipates into the environment, resulting in aging. When one bound
state forms, the energy of the quantum battery approaches a finite value. Although energy
transfer occurs in this case, charging cannot be fully sustained. When two bound states form,
the energy of the quantum battery oscillates continuously, and the maximum stored energy does
not decay spontaneously, thereby achieving ideal aging-resistant charging. This scheme enables
contactless, long-distance ``quasi-wireless'' charging for quantum batteries. It also confirms
the constructive role of decoherence in establishing coherent interconnections between the
battery and the charger. By effectively addressing the issues of energy dissipation and
distance limitations in quantum batteries, this approach provides significant theoretical
guidance for further advancing the physical implementation of quantum batteries.

\begin{figure}[htbp]
    \centering
    \includegraphics[width=0.5\textwidth]{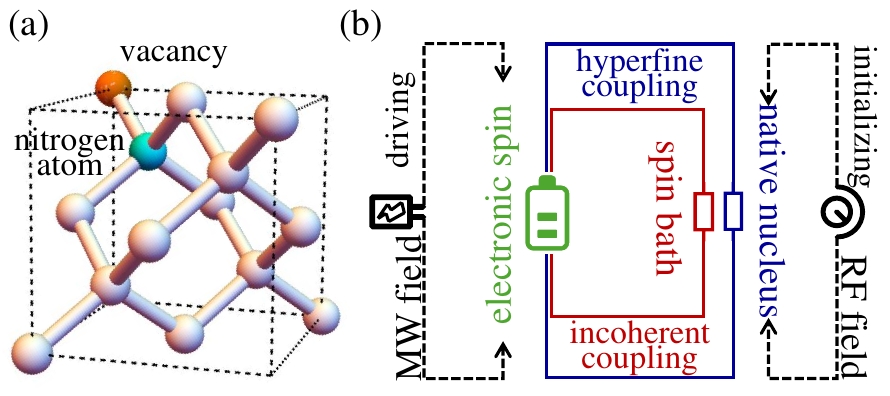}\\
    \includegraphics[width=0.5\textwidth]{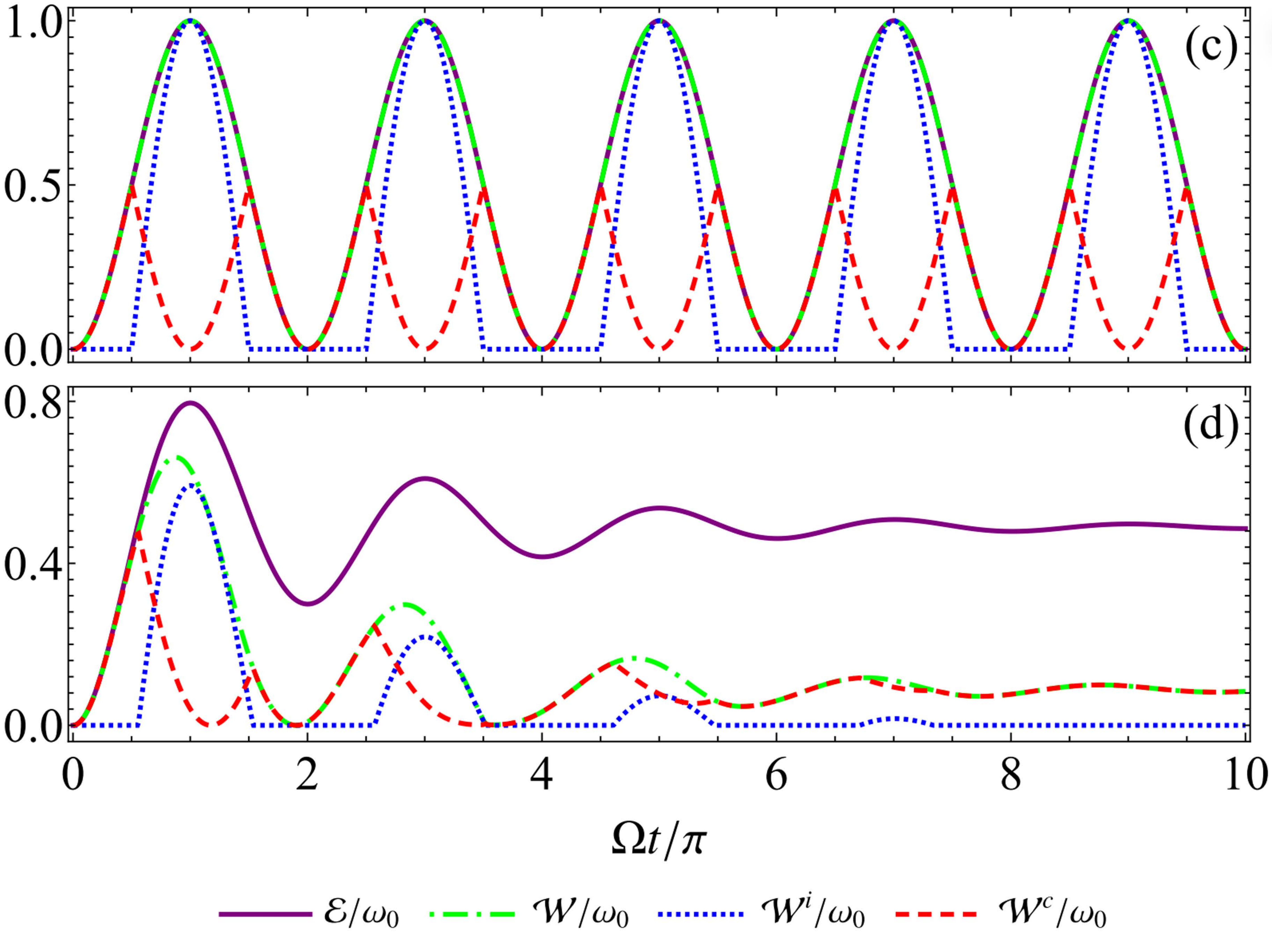}
    \caption{Quantum battery (QB) scheme based on the NV center and its charging dynamics. (a)
        Schematic of the local structure of the NV center. (b) Working mechanism of the QB. (c)
        Charging dynamics in the ideal decoherence-free case ($\gamma=0$). The coherent ergotropy
        $\mathcal{W}^c$ and the incoherent ergotropy $\mathcal{W}^i$ alternately increase and decrease with time, and
        at $\Omega t=\pi/2$, $\mathcal{W}^c$ reaches its maximum. At this point the QB is half-charged and has maximal
        quantum coherence. (d) Charging dynamics in the presence of decoherence ($\gamma/2\pi=0.1$~MHz).
        Self-discharge causes a continuous decay of the total stored energy, but the coherent
        ergotropy is more robust. This figure is adapted from Ref.~\cite{d9k1-75d4}.}
    \label{QB5}
\end{figure}

Furthermore, during the storage phase of a quantum battery, the stored energy continues to
dissipate due to inevitable decoherence effects, a phenomenon known as self-discharge.
Reference~\cite{d9k1-75d4} proposes an alternative to the traditional approach of directly suppressing
decoherence. This work reveals that the two components of the ergotropy (maximum extractable
work)~\cite{Ye2026} of a quantum battery differ in their sensitivity to decoherence. The coherent
component, which stems from quantum coherence, decays more slowly than the incoherent
component. Consequently, by actively optimizing the ratio between these two components, one can
enhance the battery's intrinsic resistance to self-discharge without eliminating decoherence
itself.

Based on this physical insight, the authors~\cite{d9k1-75d4} designed a quantum battery scheme using diamond
nitrogen-vacancy (NV) centers, as illustrated in Fig.~\ref{QB5}(a) and (b). In this scheme, electron
spins serve as the working medium, charged directly via microwave fields, while the inherent
$^{14}$N nuclear spins provide a coherent control channel to achieve the aforementioned
optimization. The performance of this scheme is shown in Fig.~\ref{QB5}(c) and (d). In the absence of
decoherence, the coherent ergotropy $\mathcal{W}^c$ and the incoherent ergotropy $\mathcal{W}^i$ alternately increase
and decrease with charging time. At $\Omega t=\pi/2$, $\mathcal{W}^c$ reaches its maximum. When decoherence is
present, $\mathcal{W}^c$ is significantly more resistant to noise than $\mathcal{W}^i$, such that the coherent
component accounts for almost all of the ergotropy in the long-time steady state. Therefore, by
optimizing the strength $\Omega$ and frequency detuning $\Delta$ of the microwave drive during the
charging phase, and preparing the $^{14}$N nuclear spins in a specific initial superposition state
using radiofrequency fields, one can maximize the coherence of the quantum battery. Under these
conditions, the proportion of coherent extractable work in the total extractable work can reach
$100\%$, effectively switching the battery's storage capability to a mode most resistant to
decoherence and thereby suppressing self-discharge. This work shifts the focus from
``decoherence control'' to the design of ``intrinsic battery properties,'' offering a new
approach to designing robust next-generation quantum batteries. This scheme exploits the long
coherence times, precise control, and ease of integration of NV centers, making it a promising
approach to suppressing decoherence and achieving long-term energy storage in solid-state
quantum batteries. Recent experimental measurements of the coherent and incoherent ergotropies
of NV center electron spins~\cite{PhysRevLett.133.180401} also provide direct technical support for the physical
implementation of this scheme.

\section{Conclusion and Outlook}\label{sec:sec5}

Quantum thermodynamics is an emerging frontier at the intersection of thermodynamics, quantum
mechanics, energy science, and information science. It is profoundly reshaping the microscopic
understanding of thermodynamic laws. Using specific examples, this paper systematically reviews
research progress in nonequilibrium dynamics, quantum thermalization, quantum fluctuation
theorems, and quantum thermodynamic devices. We introduce the two-point measurement scheme for
defining quantum thermodynamic quantities and the quantum fluctuation theorems for heat,
entropy production, and work. Furthermore, we elucidate the fundamental principles of
leveraging quantum effects to enhance the performance of quantum heat engines and quantum
batteries. Quantum thermodynamics is a vibrant and rapidly evolving field in which many
fundamental scientific questions remain open. Despite significant progress, further research is
required to eliminate many a priori assumptions of equilibrium thermodynamics from a quantum
mechanical perspective. Additionally, the design of higher-performance quantum thermodynamic
devices by exploiting a wider range of quantum effects requires continuous investigation.

Future research on quantum thermalization should further explore universal features of
thermalization in non-Markovian dynamics, strong-coupling regimes, and complex environments,
such as nonequilibrium thermal baths and structured environments. In particular, whether
noncanonical steady states induced by bound states can be observed and utilized in experiments
is an important question. Moreover, understanding information loss and system--environment
disentanglement during thermalization from the perspective of quantum information theory will
promote the deep integration of quantum thermalization theory with quantum many-body physics
and quantum statistical mechanics.

Regarding fluctuation theorems, future studies should aim to establish more universal
fluctuation relations in the strong-coupling, nonequilibrium, and non-Markovian regimes, and
even for nonthermal reservoirs. A key challenge combining theory and experiment lies in
defining and measuring work, heat, and entropy production, and verifying corresponding
fluctuation theorems under initial conditions involving quantum coherence and
system--environment entanglement. Furthermore, the potential of fluctuation theorems in
practical applications, such as efficiency fluctuations in quantum heat engines, thermodynamic
inequalities, and quantum work extraction, warrants in-depth exploration.

Future work on quantum thermodynamic devices has three main directions. The first is to make
these devices more robust and easier to integrate so that decoherence and environmental noise
do not erode their quantum advantages. The second is to explore novel quantum working
substances, such as exotic topological states of matter, anyons, and time crystals, to further
enhance performance. The third is to advance experimental and engineering work on devices such
as on-chip quantum batteries, integrated quantum heat engines, and high-precision quantum
thermometers. The goal is to move from proof-of-principle demonstrations to practical devices
in quantum energy technology.

\begin{acknowledgments}
This work was supported by the National Natural Science Foundation of China (Grant
Nos.~12375015, 12575019, 92576202, 12275109, 12247101), the Fundamental Research Funds for the
Central Universities, China (Grant No.~lzujbky-2025-jdzx07), the Natural Science Foundation of
Gansu Province, China (Grant Nos.~22JR5RA389, 25JRRA799), the Gansu Provincial Youth Talent
Individual Project, China (Grant No.~2026QNGR011), the Gansu Provincial Science and Technology
Leading Talent Support Program, China (Grant No.~26RCKA011), and the 111 Center, China (Grant
No.~B20063).
\end{acknowledgments}

\bibliographystyle{apsrev4-2}
\bibliography{ref-final}

\end{document}